\documentclass[prl,twocolumn,superscriptaddress,nofootinbib,longbibliography,floatfix]{revtex4-2}
\usepackage{amsmath,amssymb,bm}
\usepackage{graphicx}
\usepackage{xcolor}
\usepackage[colorlinks=true,linkcolor=blue!50!black,citecolor=blue!50!black,urlcolor=blue!50!black]{hyperref}

\newcommand{\Ry}{\mathrm{Ry}}
\newcommand{\aB}{a_{\rm B}}
\newcommand{\ds}{d_{\rm short}}
\newcommand{\dg}{d_{\rm gate}}
\newcommand{\nth}{n_{\rm th}}
\newcommand{\rD}{r_{\rm D}}
\newcommand{\ED}{E_{\rm D}}
\newcommand{\Veff}{V_{\rm eff}}
\newcommand{\SMref}[1]{SM, Sec.~\ref{#1}}

\begin{document}

\title{Reading fractional statistics from anyon bound-state spectra}

\author{Zhaoyu Han}
\affiliation{Department of Physics, Harvard University, Cambridge, Massachusetts 02138, USA}
\author{Zhengyan~Darius~Shi}
\affiliation{Leinweber Institute for Theoretical Physics, Stanford University, Stanford, California 94305, USA}
\author{Steven~A.~Kivelson}
\email{kivelson@stanford.edu}
\affiliation{Department of Physics, Stanford University, Stanford, California 94305, USA}

\date{\today}

\begin{abstract}
We propose a method to read anyon exchange statistics from the bound-state spectra of anyonic atoms, formed by oppositely charged anyons in a fractional Chern insulator.  Our key observation, showcased in a semiclassical theory and corroborated by exact analytical and numerical solutions, is that the mutual statistical phase splits the levels of counter-rotating orbits in a way that is insensitive to microscopic, short-distance details for large enough orbits.
We identify the condition for such orbits and show how to read out the statistical phase with circularly polarized pump--probe spectroscopy. The protocol is powerful enough to probe the separation of charge and statistics in Jain states and to distinguish the elementary anyons of the Pfaffian, anti-Pfaffian, and particle--hole Pfaffian states.
\end{abstract}

\maketitle

Anyons with fractional braiding statistics are defining excitations of topologically ordered states~\cite{Wilczek1982,Halperin1984,Arovas1984}. Their characteristics serve as fingerprints of the topological order, and the non-Abelian ones might find applications in topological quantum computation~\cite{Kitaev2003,Nayak2008}. Their fractional charge has been detected in various ways, for example by inspecting the charging steps of a quantum dot~\cite{Martin2004,Venkatachalam2011,Valentini2026}, through shot noise~\cite{dePicciotto1997,Saminadayar1997}, or through exciton sensing~\cite{Li2026anyontrion,Mostaan2025,Cui2026}. Their statistics is much harder to measure. Existing proposals that use interferometry~\cite{Chamon1997,SternHalperin2006,Bonderson2006} or anyon collisions at edge tunneling~\cite{Rosenow2016} are technically challenging~\cite{Halperin2011}, and have only recently been realized~\cite{Nakamura2020,Bartolomei2020,Nakamura2023,Lee2023,Ruelle2023,Glidic2023,Werkmeister2025,Samuelson2026}.

The recent discovery of the fractional quantum anomalous Hall effect in moir\'e materials~\cite{Cai2023,Park2023,Zeng2023,Xu2023,Lu2024}, and of more general fractional Chern insulators stabilized in a magnetic field~\cite{doi:10.1126/science.aan8458,xie2021fractional}, has unlocked a new regime of anyon dynamics, in which the anyons acquire a finite mass from the lattice potential~\cite{schleith2025anyonDispersionSphere,Yan2026anyon,iyer2026anyonBlochBands,Goncalves} and are thus mobile not only along the edges but also in the bulk. This mobility leads to rich consequences, such as conducting daughter states formed by anyons~\cite{kcm5-hx56,6bgj-bfdn,doi:10.1073/pnas.2426680122,xs7g-dmn8,SciPostPhys.19.6.150,fan2026hiddenweakpairingsuperconductivitynoninteracting,lotric2026phasesitinerantanyonslaughlins,shi2026superconductivitynonfermiliquidmetals,pichler2026microscopic,ShiAnyonDelocalizationTransitions,shi2025nonabeliantopologicalsuperconductivitymelting,zhang2025holonmetalchargedensitywavechiral,shi2026charge4esuperconductorparafermionicvortices,WangZaletel2025,HanVishwanathKhalaf2026,Zhang2026color,Mehta2026,Seo2026,Li2026resonant}, and distinctive thermodynamics of dilute anyon gases~\cite{Nakajima2025}. The kinetic energy also modifies the radial motion of a bound pair of anyons and, in particular, implies a centrifugal potential, which dispersionless anyons in a Landau level lack (Sec.~\ref{sm:landau} of the Supplemental Material, SM). For Coulomb interactions, an oppositely charged pair forms a hydrogen-like series of bound states, whose highly excited, ``Rydberg'' members correspond to large orbits in which one anyon distantly circles the other. One can then imagine such a state as a ``micro-interferometer'' and expect its level distribution to be sensitive only to the statistical phase, not to the short-distance physics.

Bound-state spectra have long been used to probe the properties of their host: e.g., shallow donor levels in semiconductors measure the band mass and dielectric constant~\cite{Kohn1957,RamdasRodriguez1981}, and charged centers in graphene reveal the atomic-collapse resonances of Dirac electrons~\cite{Wang2013collapse,Mao2016}. We extend this strategy to measure the anyon statistics from the bound-state spectra of anyonic ``atoms''~\cite{PerezFadon2026} (also called ``molecules''~\cite{MunozdelasHeras2020,Cui2026} or ``excitons''~\cite{RashbaPortnoi1993,xs7g-dmn8}) formed by two oppositely charged anyons. The ``nucleus'' can be an impurity or a photoexcited heavy carrier with a deeply trapped anyon at its core, whereas the orbiting anyon is a light anyon. The necessary components for this protocol are local probes to resolve bound states of single centers in van der Waals materials~\cite{Deng2026,Park2026traps,Ji2024,Darlington2020,Pommier2019}, terahertz and microwave probes to resolve internal transitions of excitons~\cite{Kaindl2003,Poellmann2015}, and circularly polarized pump--probe optics, which has already been applied to moir\'e heterostructures including twisted MoTe$_2$~\cite{Sie2015,Jin2018,Xiong2026}.

\begin{figure}[t]
\centering
\includegraphics[width=\linewidth]{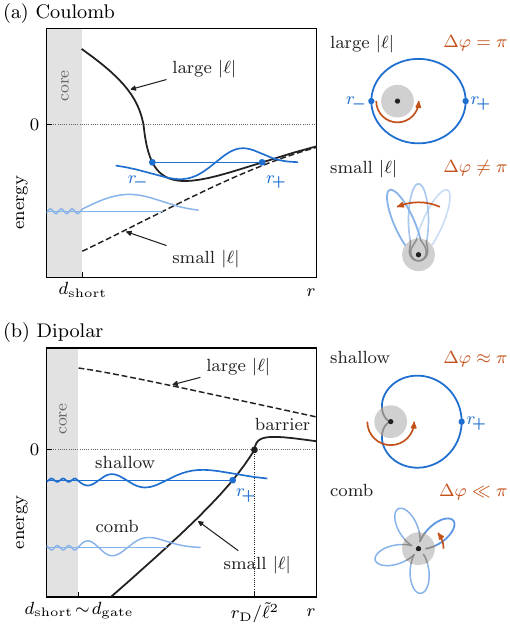}
\caption{Schematics of the effective potential, radial wave functions, and the corresponding orbits, with the core regime $r<\ds$ shaded gray and red arrows marking apsidal angles. (a)~Coulomb: For large $|\ell|$ the periapsis, $r_-$, lies outside the core, while at small $|\ell|$ the wave function enters the core. Correspondingly, the small-$|\ell|$ orbit dives into the core, swings around there, and precesses, whereas the large-$|\ell|$ ellipses have $\Delta\varphi=\pi$. (b)~Dipolar: At large $|\ell|$ (dashed), no level is bound. For sufficiently small $|\ell|$ (solid), bound states exist, but every orbit bounces off the core. Of these, the shallow bound states, near threshold, have their apoapsis $r_+$ near the barrier and so have $\Delta\varphi\approx\pi$, while the deeper comb orbits sweep an orbit-dependent $\Delta\varphi$ small compared to $\pi$.}
\label{fig:sketch}
\end{figure}

\begin{figure}[t]
\centering
\includegraphics[width=\columnwidth]{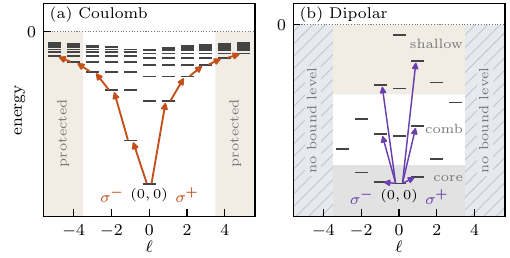}
\caption{Readout protocols on schematic level diagrams. (a)~Coulomb: from the ground state $(0,0)$, photons of one helicity climb the ladder of circular orbits ($n=0$) up to protected ones (shaded).
(b)~Dipolar: single-photon $\sigma^\pm$ transitions from $(0,0)$ change $\ell$ by $\pm1$ and $n$ arbitrarily, and thus reach all levels with $\ell=\pm1$: the core levels (gray), the comb, and the shallow levels (shaded), which encode information about $s$.}
\label{fig:protocols}
\end{figure}

Our main results are as follows: The statistics splits the otherwise degenerate levels of orbits with opposite chirality in a way that, for large enough orbits, does not depend on the microscopic structure of the anyons (Fig.~\ref{fig:sketch}). For an unscreened Coulomb attraction, these are orbits of large angular momentum, which can be prepared through absorption of microwave photons of one helicity; the energies of a few counterclockwise and clockwise levels, read from the resonant frequencies, give the statistics [Fig.~\ref{fig:protocols}(a)]. For a dipolar attraction, such as arises when the Coulomb potential is screened by a nearby gate, they are orbits near the dissociation threshold, readable from one helicity-resolved single-photon absorption spectrum [Fig.~\ref{fig:protocols}(b)].

\emph{The model.}---Consider two anyons of opposite charges $+Q_+e$ and $-Q_-e$ ($Q_\pm>0$) with mutual statistics angle $\pi s$, i.e., the wave function acquires the phase $e^{2\pi is}$ when one anyon encircles the other (for non-Abelian anyons, we assume a definite fusion channel). We work within an effective-mass approximation in which the anyon kinetic energies are $p_{\pm}^2/2m_{\pm}$ with isotropic masses, which is valid whenever the anyon band minimum occurs at a point in the Brillouin zone symmetric under at least one rotation by an angle $\theta\neq\pi$. Beyond a short-distance scale $\ds$, the relative motion is governed by~\cite{Wilczek1982,kcm5-hx56,Li2026resonant}
\begin{equation}
H=\frac{(\mathbf p-\hbar\mathbf a_s)^2}{2\mu}+V(r),\qquad \mathbf a_s=-\frac{s}{r}\,\hat{\boldsymbol\varphi},
\label{eq:H}
\end{equation}
where $\mu$ is the reduced mass ($1/\mu=1/m_++1/m_-$), $V(r)$ the interaction (which is assumed to be smooth), and $\mathbf a_s$ the vector potential of a flux $2\pi s$ concentrated at the center of the orbit. Without loss of generality, we assume $s\in(-1/2,1/2]$. The scale $\ds$ is the largest of the quasiparticle size, the lattice constant $a_0$ of the anyon unit cell, and the interaction-core radius within which the potential relative to the energy, $|V(r)-E|$, or its variation within a unit cell, $|V'(r)|a_0$, exceeds the anyon bandwidth $W$; below this length scale, the anyon bands are not parabolic, the lattice is resolved, and the valley index of the anyons enters~\cite{Cheng2016,kcm5-hx56}.
In the simplified analysis below, we lump these effects together as the physics of the core.

With the ansatz $\psi=R(r)e^{i\ell\varphi}$, where the angular momentum $\ell$ is an integer, the eigenvalue equation reduces to
\begin{equation}
-\frac{\hbar^2}{2\mu}\Big[R''+\frac{R'}{r}-\frac{\tilde\ell^2}{r^2}R\Big]+V(r)R=ER .
\label{eq:radial}
\end{equation}
The statistics enters only through the centrifugal term $\sim 1/r^2$, via the effective angular momentum $\tilde\ell\equiv\ell+s$. The levels, $E_{n,\ell}=E_n(|\tilde\ell|)$, are specified by the number of radial nodes, $n=0,1,\dots$, and by $|\tilde\ell|$.
This classic problem---a charge bound to a flux--charge composite---has been solved in several contexts~\cite{Yang1991,Lin1999,Nguyen2011,Meleshenko2013,Papic2018}, and recent works have extended it to many-anyon cases~\cite{Li2026bound,Li2026resonant,PerezFadon2026,Zhang2026gas} and applied it to anyons bound to impurities~\cite{MunozdelasHeras2020,WagnerNeupert2026,LuSantos2026b,Cui2026,Wang2026impurity,Adlong2026}. We focus on which levels reveal $s$ independently of the physics below $\ds$.

The physical picture of this problem is simple. The flux shifts the kinetic angular momentum of the orbiting anyon from $\hbar\ell$ to $\hbar\tilde\ell$, so that for $s>0$ the centrifugal barrier is stiffer for counterclockwise orbits ($\ell\ge1$) than for clockwise ones ($\ell\le-1$), thus lifting the degeneracy between ``partners'' with $\pm\ell$ that would arise in a mirror-symmetric system.
To see which levels show this splitting cleanly, we analyze the problem semiclassically~\cite{Kivelson1990}: a level is an orbit in the effective potential $\Veff=V(r)+\hbar^2\tilde\ell^2/(2\mu r^2)$ whose radial action obeys the Bohr--Sommerfeld rule $S_{\tilde \ell}(E_n)=\pi \hbar(n+ \frac 12)$, with
\begin{equation}
S_{\tilde \ell}(E) \equiv\int_{r_-}^{r_+} p_r\,dr ,\qquad \ p_r=\sqrt{2\mu\,(E-\Veff)}\ ,
\label{eq:BS}
\end{equation}
and $r_\pm$ the two classical turning points.
This gives the exact spectrum for Coulomb interactions and is qualitatively reasonable for dipolar interactions. (The solution of the dipolar case is given in \SMref{sm:dipolar}.)

The orbiting anyon rotates with angular velocity $\dot\varphi=\hbar\tilde\ell/(\mu r^2)$ while it moves radially with $\dot r=p_r/\mu$, so that $d\varphi/dr=\hbar\tilde\ell/(r^2p_r)$. It therefore sweeps most of the apsidal angle $\Delta\varphi$ (i.e., the angle subtended by the classical orbit as it traverses between its radial extrema) where its radial motion is slow compared with its angular motion, i.e., near a turning point set by the centrifugal energy. For orbits that stay far from the core, $r_+>r_-\gg\ds$, $\Delta\varphi$ is thus set by the long-distance form of $V(r)$ alone and is universal ($\Delta\varphi=\pi$ for the Coulomb attraction). An orbit can reach the core in two ways, with opposite consequences (Fig.~\ref{fig:sketch}): If it is turned back by the centrifugal energy at a periapsis inside the core, $r_-\lesssim\ds$, the angle it sweeps there depends on the core details, so that $\Delta\varphi$ acquires a core-dependent part; i.e., the orbit \emph{precesses}. If instead the attraction beats the centrifugal energy all the way down to the core, the anyon enters the core region fast and \emph{bounces} off it, accumulating little angle there, so that $\Delta\varphi$ remains essentially universal.

How do the chiral partners notice $s$?
For $|\ell| \gg 1$,
\begin{align}
E_{n,\ell}-E_{n,-\ell}\simeq 2s\  E_n'(|\ell|) \ ,
\label{eq:partners}
\end{align}
where the prime denotes the derivative with respect to $|\tilde\ell|$. As shown in \SMref{sm:split}, if we compute $E_n$ from the semiclassical expression in Eq.~\eqref{eq:BS} and make use of the classical relation $\big(\partial S_{\tilde\ell}/\partial|\tilde\ell|\big)_E=-\hbar\Delta\varphi$, where $\Delta\varphi$ is the apsidal angle, we can re-express Eq.~\eqref{eq:partners} as
\begin{equation}
E_{n,\ell}-E_{n,-\ell}\simeq2s \left(\frac{\Delta\varphi}{\pi}\right)\,\frac{\partial E_n(|\ell|)}{\partial n}.
\label{eq:split}
\end{equation}
The splitting in units of the local radial level spacing, $\partial E_n/\partial n$, is therefore independent of short-distance details to the extent that $\Delta\varphi$ is. Since most of $\Delta\varphi$ is swept near the turning points set by the centrifugal energy, the result depends only on the long-distance form of $V(r)$ so long as these turning points lie outside the core. Conversely, if the orbit precesses inside the core, $\Delta\varphi$ and the splitting acquire a core-structure-dependent part (Fig.~\ref{fig:sketch}).

\emph{Unscreened Coulomb.}---Consider first the pure Coulomb case, $V(r)=-Q_+Q_-e^2/\varepsilon r$. Then Eq.~\eqref{eq:radial} describes two-dimensional hydrogen threaded by a point flux, which is exactly solvable~\cite{Yang1991,Lin1999}:
\begin{equation}
E_{n,\ell}=-\frac{\Ry}{\tilde n^2},\qquad \tilde n\equiv n+|\tilde\ell|+\tfrac12,
\label{eq:hydrogen}
\end{equation}
where $\Ry=\hbar^2/2\mu\aB^2$ and $\aB=\varepsilon\hbar^2/\mu Q_+Q_-e^2$ is the Bohr radius, and $n\geq 0$. As in hydrogen, the levels with equal $N=n+|\ell|$ form shells, but, for $s\ge0$, each shell splits into a counterclockwise subshell ($\ell\ge0$) with $\tilde n=N+\frac12+s$ and a clockwise one ($\ell\le-1$) with $\tilde n=N+\frac12-s$. The offset of $2s$ between the two chiral Rydberg series is a fingerprint of the statistics; the charges enter only through $\Ry$.
The offset is exactly $2s$ because a Kepler orbit is a closed ellipse, and $\Delta\varphi=\pi$ for any ellipse.

To assess the sensitivity of this result to short-distance physics, note that the turning points [Fig.~\ref{fig:sketch}(a)] are
\begin{equation}
r_\pm=\aB\tilde n^2\Big[1\pm\sqrt{1-\tilde\ell^2/\tilde n^2}\,\Big],
\label{eq:turning}
\end{equation}
and in particular the point of closest approach, $r_-$, satisfies the inequalities $\aB\tilde\ell^2/2<r_-\le\aB\tilde\ell^2$, set by the angular momentum alone: orbits of small $|\ell|$, however large their $n$, are needles that dive into the core, where their apsidal angle acquires a detail-dependent part; their levels pick up non-universal phase shifts (quantum defects), as do the low-$\ell$ Rydberg series of alkali atoms~\cite{Gallagher1994}.
Orbits with $|\ell| \gg\ell_{\rm min} \equiv \sqrt{2\ds/\aB}$ are protected from the core by a centrifugal wall; their levels are ``protected.'' We have checked in a hard-core model that the partners $(n,\pm\ell)$ of Eq.~\eqref{eq:split} reproduce the offset $2s$ accurately (within $0.05\%$ for $n=0$ and $0.2\%$ for $n=4$) for all $|\ell|\ge\ell_{\rm min}+2$ (\SMref{sm:coulombchecks}).

Without assuming knowledge of any microscopic parameters (such as $\Ry$), one can obtain a direct measurement of the statistical phase from the energies and quantum numbers of four states with $|\ell|>\ell_{\rm min}$, through
\begin{equation}
s=\tfrac12+\frac{X_{n,\ell}-X_{n,-\ell-1}}{X_{n,\ell+1}-X_{n,\ell}+X_{n,-\ell-1}-X_{n,-\ell}},
\label{eq:fourlevel}
\end{equation}
where $X_{n,\ell}=1/E_{n,\ell}$ and $\ell\ge1$. This is exact for the levels of Eq.~\eqref{eq:hydrogen}, because $X=-\tilde n^2/\Ry$ is quadratic in $\tilde n$ (\SMref{sm:fourlevel}). In particular, with a protocol that maintains $n=0$, one can directly infer $s$ from a measurement of $E_{0,\pm\ell}$ and $E_{0,\pm(\ell+1)}$.

The requisite states can be prepared by exploiting the fact that electric-dipole transitions induced by light with helicity $\sigma^+$ change $\ell\to\ell+1$, while light with the opposite helicity ($\sigma^-$) lowers $\ell$ by 1. Thus, we can selectively excite them with the following iterative process [Fig.~\ref{fig:protocols}(a)]: (i)~Prepare the system in its ground state, $(n,\ell)=(0,0)$. (ii)~Induce a transition to a state with $\ell=1$ through the absorption of a $\sigma^+$ photon. Transitions are allowed to states with different values of $n$, but the lowest-energy transition is necessarily to the state with the lowest value of $n$, i.e., the $(0,1)$ state. (iii)~Iterate this procedure $\ell$ times, which leads to the $(0,\ell)$ state. The energy of this state relative to the ground state is the sum of the photon energies used at each stage, $\hbar\omega_{|\ell|}^{\pm}\equiv E_{0,\pm(|\ell|+1)}-E_{0,\pm|\ell|}$. The energy $E_{0,0}$ can be measured separately as the ionization energy of the $(0,0)$ state. States $(0,-\ell)$ are prepared with the same protocol using $\sigma^-$ light. This is the simplest protocol, and more levels, if available, can be used in the fitting to reduce systematic errors (SM, Secs.~\ref{sm:valley} and \ref{sm:stray}).

\emph{Model-independent readout.}---There is an alternative readout of the same ladders that does not assume the $1/r$ form. It applies whenever there are bound states with $|\ell|\gtrsim\ell_{\rm min}$, as for any attraction that decays more slowly than $1/r^2$.

One climbs both ladders to protected $|\ell|$ as above and uses only the fact that the energies of the large-$|\ell|$ orbits follow one smooth function for both chiralities, $E_{0,\ell}=f(|\tilde\ell|)$. The rungs then follow one smooth function as well, $\hbar\omega_{|\ell|}^\pm=g(|\ell|\pm s)$ with $g(x)=f(x+1)-f(x)$, and the difference $\delta\omega_{|\ell|}=\omega_{|\ell|}^+-\omega_{|\ell|}^-$ and the mean $\bar\omega_{|\ell|}$ of the two rungs give
\begin{equation}
s\simeq\frac{\delta\omega_{|\ell|}+\delta\omega_{|\ell|+1}}{4(\bar\omega_{|\ell|+1}-\bar\omega_{|\ell|})} ,
\label{eq:estimate}
\end{equation}
which uses only the four protected lines $\omega_{|\ell|}^\pm$ and $\omega_{|\ell|+1}^\pm$. Its error, set by the third derivative of $g$, is $1.3\%$ at $|\ell|=7$ for Coulomb and falls off as $1/\ell^2$, like the Berry-curvature shift discussed below, so that extrapolating in $1/\ell^2$ removes both. We have checked in a hard-core model that, unlike Eq.~\eqref{eq:fourlevel}, this estimate is insensitive to screening by gates as close as $2r_+$ (\SMref{sm:coulombchecks}).

\emph{Single-gate screened Coulomb (dipolar) interaction.}---Suppose now that one gate, at a distance $\dg$, is close.
Each charge and its mirror image in the gate form a dipole normal to the layer, and at large separations beyond $\dg$ the two dipoles attract:
\begin{equation}
V(r)=-\frac{Q_+Q_-e^2}{\varepsilon}\Big[\frac1r-\frac{1}{\sqrt{r^2+4\dg^2}}\Big]\simeq-\frac{C_3}{r^3},
\label{eq:singlegate}
\end{equation}
with $C_3=2Q_+Q_-e^2\dg^2/\varepsilon$. We assume $\dg\sim\ds$, so that the large orbits feel primarily the dipolar tail.

This tail reverses the roles of the two ends of the orbit [Fig.~\ref{fig:sketch}(b)]. The attraction now beats the centrifugal energy at short distances and loses to it at long distances, beyond $\rD/\tilde\ell^2$, where $\rD\equiv2\mu C_3/\hbar^2=4\dg^2/\aB$. No centrifugal wall keeps the classical orbits out of the core; instead, every bound-state orbit falls into the core and bounces off it. Moreover, there are only a finite number of bound states, and none with large $|\ell|$. The Coulomb strategy of climbing to large $|\ell|$ is therefore not available.

Fortunately, on approaching the core, the anyon arrives fast and nearly head-on, so it bounces off the core while sweeping almost no angle along the core portion of its trajectory. Moreover, this portion of the trajectory is nearly the same for all weakly bound levels and for both chiralities.
 Near the turning point, $r_+$, where the classical trajectory is far outside the core region,
the anyon slows down and swings around its partner, sweeping $\Delta\varphi=\pi$ at threshold.
Thus, while the deeper bound states have complex trajectories, which depend only weakly on $s$ and strongly on details of the potential at short distances, the weakly bound states have a simple, detail-independent dependence on $s$ and on the radial quantum number $n$.

The levels thus fall into three groups [Fig.~\ref{fig:protocols}(b)]: \emph{shallow} levels, whose energies depend on $s$ in a simple, calculable way; deeper \emph{comb} levels, whose orbits turn in the dipolar region and sweep a small angle, so that they are nearly blind to $s$; and the deepest, \emph{core} levels, which remain mostly inside the core and depend strongly on short-distance physics.

If the core is small compared with the barrier radius, $\ds\ll\rD/\tilde\ell^2$, the shallow and comb levels of each partner follow a single rule, as in the quantum-defect theory of molecules near dissociation~\cite{LeRoyBernstein1970,GribakinFlambaum1993,Gao1998,Gao2001}:
\begin{equation}
\nth-n=\Theta\big(|E_{n,\ell}|/\ED,\,|\tilde\ell|\big),\qquad\ED\equiv\frac{\hbar^2}{2\mu\rD^2}.
\label{eq:dipolar}
\end{equation}
Here $\Theta$ is a known universal function (\SMref{sm:dipolar}), and the quantum number $\nth$ of the threshold absorbs all the physics of the core. At threshold, $\Theta=|\tilde\ell|$, so that the partners are offset by a fraction $2s$ of a level spacing, as in the Coulomb case; deep in the comb, $\Theta$ approaches the LeRoy--Bernstein form $0.713\,(|E|/\ED)^{1/6}$,
which is independent of $s$.

The readout is simpler than in the Coulomb case, because a single photon reaches each level [Fig.~\ref{fig:protocols}(b)]: (i)~Prepare the atom in its ground state, $(0,0)$. (ii)~Record the absorption lines of weak $\sigma^+$ ($\sigma^-$) light, which from $(0,0)$ lead only to $\ell=+1$ ($-1$): each helicity gives the levels of one partner, measured from a common reference. (iii)~Fit both series to Eq.~\eqref{eq:dipolar}. Besides $s$, the fit has a few unknowns: the scale $\ED$, the reference $E_{0,0}$, and $\nth$. With enough levels outside the core, the fit determines all of them, but the levels play different roles: the deep comb levels, nearly blind to $s$, fix $\ED$, $E_{0,0}$, and $\nth$; on the other hand, the least-bound levels, whose sensitivity to $|\tilde\ell|$ is largest, carry most of the information that fixes $s$.
  The fit thus needs at least two comb levels per partner and one level close to threshold, but no level at threshold. We have checked in a hard-core model that this fit recovers $s$ accurately (\SMref{sm:dipolarfit}).

\emph{Implications of $s$ for the parent topological order.}---In terms of the topological spins $h$, the mutual braiding phase of anyons $a$ and $b$ in the fusion channel $c$ is $s=h_a+h_b-h_c \pmod 1$~\cite{Kitaev2006,Nayak2008}, up to a sign set by the chirality. In the simplest case, an atom formed by an anyon $a$ and its antiparticle $\bar a$ created locally from the ground state is in the vacuum fusion channel and has $s=2h_a$: the spectrum of this anyonic atom measures the topological spin $h_a$ modulo $\frac12$, i.e., the exchange phase up to $\pi$. For Laughlin states at filling $\nu$, $s=Q_+Q_-/\nu$ follows from the charges, but in general it does not: the charge-$e/5$ quasihole of the Jain state at $\nu=2/5$ has $h=3/10$~\cite{WenZee1992}, so that the quasihole--quasielectron pair has $s=3/5\equiv-2/5$, whereas $Q_+Q_-/\nu=1/10$.

Measuring $s$ in this way can also discriminate between candidate orders at the same filling. The paired composite Fermi liquid states at $\nu=1/2$ follow Kitaev's sixteenfold way, labeled by the Chern number $\nu_{\rm K}$ of the paired composite fermions modulo 16~\cite{ReadGreen2000,Kitaev2006}. Their charge-$e/4$ quasihole has $h=(\nu_{\rm K}+1)/16$, so that a pair created locally out of the vacuum has $s=(\nu_{\rm K}+1)/8$ (mod 1): $\frac14$ for the Pfaffian ($\nu_{\rm K}=1$)~\cite{MooreRead1991}, $0$ for the particle--hole Pfaffian ($\nu_{\rm K}=-1$)~\cite{Son2015}, $-\frac14$ for the anti-Pfaffian ($\nu_{\rm K}=-3$)~\cite{Levin2007,Lee2007}, $\frac18$ for strong pairing ($\nu_{\rm K}=0$), and $\frac38$ for the 331 state ($\nu_{\rm K}=2$)~\cite{Halperin1983}. With the fusion channel fixed, $s$ thus determines $\nu_{\rm K}$ modulo 8; if it is not known, as for anyons captured one by one by an impurity, the $\psi$ fusion channel shifts $s$ by $\frac12$, and $\nu_{\rm K}$ is determined modulo 4. Either way, $4s\in\mathbb Z$ singles out the non-Abelian states (odd $\nu_{\rm K}$). In fact, this diagnostic holds beyond paired composite fermions: an Abelian order at half filling whose charge-$e/4$ anyons have $4s\in\mathbb Z$ needs at least 64 anyon types (\SMref{sm:minimalorder}), whereas these non-Abelian states have six, so that observing $4s\in\mathbb Z$ would constitute strongly suggestive evidence of non-Abelian order. This test does not require infinite precision: in every Abelian order with fewer than 64 anyon types, $s$ differs from quarter-integers by at least $1/56$ (\SMref{sm:minimalorder}).

More complex anyonic atoms may sharply distinguish non-Abelian from Abelian orders by directly probing non-Abelian fusion. When multiple anyons constitute the core, the measured $s$ reflects its total topological charge. In an Abelian order, this charge is fixed by the anyons that constitute the core, so that the atom has a single spectrum. In a non-Abelian order, however, the same anyons can fuse into several topological channels, each with its own spectrum (these spectra do not mix, because the outer anyon cannot change the charge it encircles). In the Pfaffian state, for example, two charge-$e/4$ quasiholes from different vacuum pairs fuse into $1$ or $\psi$ with equal probability, so that an orbiting anyon of charge $-e/4$ sees $s=\pm\frac14$: the partner splitting takes either sign at random. An Abelian order can at best mimic this with distinct anyon types of equal charge; the 331 state has this property, but the simpler atom made of a $\pm e/4$ pair ($s=\frac38$) tells it apart.

\emph{An estimate for twisted MoTe$_2$.}---To determine the practical viability of the proposed approach, we make rough estimates of the expected magnitudes of the various spectral features for the fractional Chern insulator, $3.7^\circ$ twisted MoTe$_2$~\cite{Cai2023,Park2023}, at filling $2/3$. We consider the simplest anyonic atom, a charge-$e/3$ anyon bound to a center of net charge $-e/3$, e.g., an impurity of charge $-e$ holding two quasiholes, which has $s=1/3$. Microscopic calculations give a quasihole band of width $W\simeq1.1$~meV and a band mass of the order of the free-electron mass $m_{\rm e}$~\cite{Yan2026anyon,Goncalves}, so that we take $\mu\sim m_{\rm e}$ for this crude estimate. With $\varepsilon\simeq5$, this gives $\aB\simeq2.4$~nm, $\Ry\simeq6.7$~meV, and $\ds\simeq Q_+Q_-e^2/\varepsilon W\simeq29~{\rm nm}\simeq12\,\aB$: the narrow band makes the core large and the level spacings small.

For the Coulomb protocol, the first protected orbit has $|\ell|=7$ and $r_+\simeq200$~nm, so that both gates must be about $1~\mu$m away. The four levels used lie 86--130~$\mu$eV below threshold, and the last ladder lines at $23$ and $30~\mu$eV (5.7 and 7.3~GHz). A single readout determines $s$ to 1\% (i.e., to $0.003$) if the lines are known to $\sim10$~MHz, within reach of near-field microwave spectroscopy of single centers~\cite{Baumann2015,Mi2017}, and $E_{0,0}$ only to $\sim10~\mu$eV. Removing the Berry-curvature shift discussed below requires a few more protected rungs and an extrapolation, which tightens the requirement on the lines to a few MHz (\SMref{sm:coulombchecks}). The single-gate protocol is far more demanding in this material: it binds too few levels for the fit, and the levels that carry $s$ must be resolved to about $0.1~\mu$eV (\SMref{sm:mote2dip}).

\emph{Further realistic factors.}---The valley index of the anyons~\cite{Cheng2016,kcm5-hx56,HanVishwanathKhalaf2026} acts only at short distances, so that it splits each level only through the core, and the trigonal warping of the anyon band adds a fine structure along the orbit (\SMref{sm:valley}). The Berry curvature $\Omega$ of the anyon bands is different: its anomalous velocity adds to $\Veff$ the term $\frac12\Omega(V'/r)\tilde\ell$~\cite{Zhou2015}, which is odd in $\tilde\ell$ and mimics a shift of $s$. For the protected Coulomb orbits, this shift falls off as $1/\ell^2$, unlike $s$, so that an extrapolation over a few protected rungs removes it, together with the residual error of Eq.~\eqref{eq:estimate}. For the dipolar levels, the term is largest near the core, where it makes $\nth$ depend on the chirality, so that the fit must allow a separate $\nth$ for each partner; such a fit also absorbs the weak dependence of $\nth$ on $|\tilde\ell|$ that a finite core produces (SM, Secs.~\ref{sm:dipsc} and \ref{sm:berry}). The extended orbits are also sensitive to stray electric fields; we estimate these and the other factors in Sec.~\ref{sm:realistic} of the SM.

\begin{acknowledgments}
We thank Jiachen Yu, Taige Wang, Pavel Nosov, Ashvin Vishwanath, Andrea Young, and especially Xiaodong Xu and Eslam Khalaf for helpful discussions. Z.H. was supported by the Gordon and Betty Moore Foundation EPiQS Award 8683. Z.D.S. was supported by a Leinweber Institute for Theoretical Physics postdoctoral fellowship at Stanford University and in part by the Gordon and Betty Moore Foundation EPiQS initiative, Grant GBMF8686.01. S.A.K. was supported, in part, by NSF-BSF award DMR-2310312 at Stanford.
Claude (Opus 5.5) and GPT 6.2-Astra were used interactively to derive the results and create the plots. The authors reviewed and revised all AI-assisted material.
\end{acknowledgments}

\bibliography{anyonic_atoms}

\clearpage
\onecolumngrid
\begin{center}
{\large\bfseries Supplemental Material for\\[2pt] ``Reading fractional statistics from anyon bound-state spectra''}\\[6pt]
Zhaoyu Han, Zhengyan Darius Shi, and Steven A. Kivelson
\end{center}
\vspace{4pt}

\setcounter{secnumdepth}{2}
\setcounter{section}{0}\setcounter{subsection}{0}
\setcounter{equation}{0}\setcounter{figure}{0}\setcounter{table}{0}
\renewcommand{\thesection}{S\arabic{section}}
\renewcommand{\thesubsection}{\thesection.\arabic{subsection}}
\renewcommand{\theequation}{S\arabic{equation}}
\renewcommand{\thefigure}{S\arabic{figure}}
\renewcommand{\thetable}{S\arabic{table}}
\makeatletter\renewcommand{\p@subsection}{}\makeatother

This Supplemental Material is self-contained. Section~\ref{sm:semiclassics} restates the model and derives the semiclassical relations used throughout. Sections~\ref{sm:coulomb} and \ref{sm:dipolar} treat the Coulomb and the dipolar attraction, each in the same order: the semiclassical picture, the structure of the exact solution, and numerical checks, with the models used stated explicitly. Section~\ref{sm:landau} contrasts anyons of finite mass with anyons in a Landau level, Sec.~\ref{sm:minimalorder} proves the bound on Abelian orders at half filling quoted in the main text, and Sec.~\ref{sm:realistic} estimates the effects of the lattice, the Berry curvature, and stray electric fields. Equations and figures without the prefix S refer to the main text.

\section{Model and semiclassical description}
\label{sm:semiclassics}

We first restate the model (Sec.~\ref{sm:model}). The semiclassical analysis then answers one question: which levels carry the statistics independently of the core? The answer rests on three results, which we derive in turn: the Bohr--Sommerfeld rule with the Langer form of the centrifugal term, which is exact for the Coulomb attraction (Sec.~\ref{sm:BS}); the relation between the splitting of the partners and the apsidal angle (Sec.~\ref{sm:split}); and the way the angular velocity distributes that angle along the orbit, which decides whether an orbit that reaches the core precesses or bounces (Sec.~\ref{sm:bounce}).

\subsection{Model and notation}
\label{sm:model}

Two anyons of charges $+Q_+e$ and $-Q_-e$ ($Q_\pm>0$) and isotropic band masses $m_\pm$, with mutual statistics $s\in(-\frac12,\frac12]$, i.e., with the phase $e^{2\pi is}$ acquired when one anyon encircles the other, move relative to each other according to [Eq.~\eqref{eq:H}]
\begin{equation}
H=\frac{(\mathbf p-\hbar\mathbf a_s)^2}{2\mu}+V(r),\qquad\mathbf a_s=-\frac{s}{r}\,\hat{\boldsymbol\varphi},
\label{eq:SH}
\end{equation}
where $1/\mu=1/m_++1/m_-$. This description holds beyond the core radius $\ds$, inside which the structure of the quasiparticles, the lattice, and the valley index of the anyons matter. With $\psi=R(r)e^{i\ell\varphi}$ and integer $\ell$, the radial equation reads [Eq.~\eqref{eq:radial}]
\begin{equation}
-\frac{\hbar^2}{2\mu}\Big[R''+\frac{R'}{r}-\frac{\tilde\ell^2}{r^2}R\Big]+V(r)R=ER,\qquad\tilde\ell\equiv\ell+s,
\label{eq:Sradial}
\end{equation}
so that the statistics enters only through the centrifugal term. The levels, $E_{n,\ell}=E_n(|\tilde\ell|)$, are labeled by the number of radial nodes, $n=0,1,\dots$, and by $\ell$. For $\ell\ge1$, the \emph{partners} $(n,\ell)$ and $(n,-\ell)$ have $|\tilde\ell|=\ell+s$ and $\ell-s$, respectively.

We use the Bohr radius $\aB=\varepsilon\hbar^2/\mu Q_+Q_-e^2$ and the energy $\Ry=\hbar^2/2\mu\aB^2$, in terms of which the Coulomb attraction reads
\begin{equation}
V_{\rm C}(r)=-\frac{Q_+Q_-e^2}{\varepsilon r}=-\frac{2\Ry\,\aB}{r}.
\label{eq:SVC}
\end{equation}
Metallic gates screen it. Two gates at a distance $d$ above and below the layer give, by the method of images,
\begin{equation}
V_{\rm dual}(r)=-2\Ry\,\aB\sum_{m=-\infty}^{\infty}\frac{(-1)^m}{\sqrt{r^2+(2md)^2}}=-\frac{4\Ry\,\aB}{d}\sum_{m=0}^{\infty}K_0\Big(\frac{(2m+1)\pi r}{2d}\Big),
\label{eq:Sdual}
\end{equation}
which is Coulomb-like for $r\ll d$ and decays exponentially for $r\gg d$. A single gate at a distance $\dg$ gives [Eq.~\eqref{eq:singlegate}]
\begin{equation}
V_{\rm single}(r)=-2\Ry\,\aB\Big[\frac1r-\frac{1}{\sqrt{r^2+4\dg^2}}\Big]\simeq-\frac{C_3}{r^3},\qquad C_3=4\Ry\,\aB\dg^2,
\label{eq:Ssingle}
\end{equation}
where the dipolar form holds for $r\gg\dg$.

\subsection{Langer-corrected Bohr--Sommerfeld rule}
\label{sm:BS}

In the semiclassical picture, a level is an orbit in the effective potential $\Veff=V(r)+\hbar^2\tilde\ell^2/2\mu r^2$ whose radial action is quantized [Eq.~\eqref{eq:BS}],
\begin{equation}
S_{\tilde\ell}(E_n)\equiv\int_{r_-}^{r_+}p_r\,dr=\pi\hbar\big(n+\tfrac12\big),\qquad p_r=\sqrt{2\mu\,(E-\Veff)},
\label{eq:SBS}
\end{equation}
where $r_\pm$ are the turning points. To justify this form of the centrifugal term, we change the variable to $x=\ln r$. The radial derivatives become $d/dr=r^{-1}d/dx$, and multiplying Eq.~\eqref{eq:Sradial} by $-2\mu r^2/\hbar^2$ gives
\begin{equation}
-\frac{d^2R}{dx^2}+\Big[\tilde\ell^2-\frac{2\mu r^2}{\hbar^2}\big(E-V(r)\big)\Big]R=0.
\label{eq:A1}
\end{equation}
This is a one-dimensional Schr\"odinger equation at zero energy on the whole line $-\infty<x<\infty$. The centrifugal term has become the constant $\tilde\ell^2$, and the binding enters through the term $-(2\mu r^2/\hbar^2)(E-V)$. The Wentzel--Kramers--Brillouin (WKB) solutions oscillate where the local wave number
\begin{equation}
k(x)=\Big[\frac{2\mu r^2}{\hbar^2}\big(E-V(r)\big)-\tilde\ell^2\Big]^{1/2}
\end{equation}
is real, and the standard connection formulas at the two turning points give $\int k\,dx=\pi(n+\frac12)$. Since $dx=dr/r$, we have $\hbar k\,dx=p_r\,dr$, which is Eq.~\eqref{eq:SBS}.

The centrifugal energy thus appears as $\hbar^2\tilde\ell^2/2\mu r^2$, rather than the $\hbar^2(\tilde\ell^2-\frac14)/2\mu r^2$ that a WKB treatment in $r$ would give: this is the Langer correction~\cite{Langer1937}. It matters most at small $|\tilde\ell|$, and it makes the rule exact for the Coulomb attraction. In the variable $x$, the Coulomb problem becomes a Morse oscillator, whose semiclassical spectrum is exact, and for $E=-\Ry/\tilde n^2$ one finds
\begin{equation}
\int_{r_-}^{r_+}p_r\,dr=\pi\hbar\,\big(\tilde n-|\tilde\ell|\big),
\label{eq:Scoulombaction}
\end{equation}
so that Eq.~\eqref{eq:SBS} gives $\tilde n=n+|\tilde\ell|+\frac12$, the exact spectrum of Sec.~\ref{sm:fourlevel}.

\subsection{Splitting of the partners and the apsidal angle}
\label{sm:split}

Here we derive the relation of the main text [Eqs.~\eqref{eq:partners} and \eqref{eq:split}],
\begin{equation}
E_{n,\ell}-E_{n,-\ell}\simeq2s\,\frac{\partial E_n}{\partial|\tilde\ell|}=2s\,\frac{\Delta\varphi}{\pi}\,\frac{\partial E_n}{\partial n},
\label{eq:Ssplit}
\end{equation}
where $\Delta\varphi$ is the apsidal angle, the angle swept by the classical orbit between its radial extrema. The derivation takes three steps.

\emph{(i) One function for both chiralities.} The radial equation depends on $\ell$ only through $\tilde\ell^2$, so that the levels of both chiralities follow one function, $E_{n,\ell}=E_n(|\tilde\ell|)$. For $\ell\ge1$, the partners sit at $|\tilde\ell|=\ell\pm s$, and a Taylor expansion about the midpoint $|\tilde\ell|=\ell$ gives
\begin{equation}
E_{n,\ell}-E_{n,-\ell}=E_n(\ell+s)-E_n(\ell-s)=2s\,\frac{\partial E_n}{\partial|\tilde\ell|}+O\Big(s^3\,\frac{\partial^3E_n}{\partial|\tilde\ell|^3}\Big).
\label{eq:symdiff}
\end{equation}
The symmetric difference cancels all even orders, so that the first correction is cubic in $s$.

\emph{(ii) Derivatives of the action.} We write the radial action of Eq.~\eqref{eq:SBS} as $S(E,L)$, where $L=\hbar|\tilde\ell|$ is the magnitude of the kinetic angular momentum, $\mu r^2\dot\varphi=\hbar\tilde\ell$, and $p_r=[2\mu(E-V)-L^2/r^2]^{1/2}$. Because $p_r$ vanishes at the turning points $r_\pm$, the derivatives act only on the integrand. With $\dot r=p_r/\mu$ and $|\dot\varphi|=L/\mu r^2$,
\begin{align}
\Big(\frac{\partial S}{\partial E}\Big)_L&=\int_{r_-}^{r_+}\frac{\mu\,dr}{p_r}=\frac{T_r}{2},\\
\Big(\frac{\partial S}{\partial L}\Big)_E&=-\int_{r_-}^{r_+}\frac{L\,dr}{r^2p_r}=-\int_{r_-}^{r_+}\Big|\frac{d\varphi}{dr}\Big|\,dr=-\Delta\varphi.
\label{eq:dSdL}
\end{align}
The first integral is the time from periapsis to apoapsis, half the radial period $T_r$; the second is the angle swept meanwhile, the apsidal angle.

\emph{(iii) Implicit differentiation.} The quantization condition $S(E_n,L)=\pi\hbar(n+\frac12)$ holds for all $n$ and $L$. Differentiating it with respect to $n$ at fixed $L$, and with respect to $L$ at fixed $n$, gives
\begin{align}
\frac{\partial E_n}{\partial n}&=\frac{\pi\hbar}{(\partial S/\partial E)_L}=\frac{2\pi\hbar}{T_r},\\
\frac{\partial E_n}{\partial|\tilde\ell|}&=-\hbar\,\frac{(\partial S/\partial L)_E}{(\partial S/\partial E)_L}=\frac{2\hbar\,\Delta\varphi}{T_r}=\frac{\Delta\varphi}{\pi}\,\frac{\partial E_n}{\partial n}.
\end{align}
Inserted into Eq.~\eqref{eq:symdiff}, this gives Eq.~\eqref{eq:Ssplit}, with $\Delta\varphi$ and $\partial E_n/\partial n$ evaluated on the orbit with $|\tilde\ell|=\ell$.

\emph{Interpretation and checks.} The two derivatives are $\hbar$ times the radial frequency $\omega_r=2\pi/T_r$ and the mean angular frequency $\omega_\varphi=2\Delta\varphi/T_r$, whose ratio is $\Delta\varphi/\pi$. Equivalently, in one radial period the anyon advances by $2\Delta\varphi$ around its partner and collects the Aharonov--Bohm phase $2s\Delta\varphi$. The partners collect opposite phases, and a phase difference $4s\Delta\varphi$ per period shifts the levels by $(4s\Delta\varphi/2\pi)\,\hbar\omega_r$, which is Eq.~\eqref{eq:Ssplit}. Three cases check the result. For Coulomb, $E_n$ depends only on $n+|\tilde\ell|$, so that $\Delta\varphi=\pi$, the closed Kepler ellipse, and the offset of $\tilde n$ is exactly $2s$. For an isotropic harmonic oscillator, $E=\hbar\omega(2n+|\tilde\ell|+1)$ gives $\Delta\varphi=\pi/2$, a centered ellipse, and Eq.~\eqref{eq:Ssplit} gives the exact splitting $2s\hbar\omega$. For $V\propto-r^{-3/2}$, whose apsidal angles are about $1.5\pi$, Eq.~\eqref{eq:Ssplit} agrees with the exact levels to within $1.5\%$ for $|\ell|\ge8$.

\subsection{Where the angle is swept: bouncing and precession}
\label{sm:bounce}

Equation~\eqref{eq:Ssplit} ties the splitting to $\Delta\varphi$, so that the splitting is as universal as the part of the orbit on which $\Delta\varphi$ is swept. By Eq.~\eqref{eq:dSdL}, the angle swept while the radius changes by $dr$ is
\begin{equation}
d\varphi=\frac{L\,dr}{r^2\,p_r},
\label{eq:dphidr}
\end{equation}
the ratio of the angular velocity, $L/\mu r^2$, to the radial velocity, $p_r/\mu$. It is large where the radial motion is slow and small where it is fast. Near a turning point set by the centrifugal energy, $p_r\to0$, and the anyon swings around its partner; this is where most of $\Delta\varphi$ is swept, for instance near the periapsis of an eccentric Kepler ellipse. Where the attraction dominates the centrifugal energy, $p_r\gg L/r$, and the anyon moves nearly radially. An orbit that reaches the core therefore does so in one of two ways, which Fig.~\ref{fig:sketch} illustrates.

\emph{Precession.} If the centrifugal turning point lies inside the core, the anyon swings around its partner there, and the angle it sweeps in the core depends on the core. The low-$|\ell|$ Coulomb orbits are of this kind: the periapsis of an eccentric orbit approaches $\aB\tilde\ell^2/2$, which lies inside $\ds$ for $|\tilde\ell|<\ell_{\rm min}$ (Sec.~\ref{sm:orbits}), and such a needle sweeps almost all of its angle near the periapsis. The core thus changes $\Delta\varphi$ by an amount that depends on its structure but hardly on $n$, so that successive radial periods rotate the orbit (it precesses), and the levels acquire quantum defects.

\emph{Bouncing.} If the attraction beats the centrifugal energy all the way down to the core, the anyon arrives fast and nearly head-on and is turned back by the core while sweeping little angle. For the dipolar attraction, $p_r\simeq\hbar(\rD/r^3)^{1/2}\gg L/r$ for $r\ll\rD/\tilde\ell^2$, where $\rD$ is defined in Sec.~\ref{sm:dipscales}, so that Eq.~\eqref{eq:dphidr} gives $d\varphi\simeq|\tilde\ell|(r/\rD)^{1/2}dr/r$, and the angle swept within a distance $r$ of the center is
\begin{equation}
\varphi(r)\simeq2|\tilde\ell|\Big(\frac{r}{\rD}\Big)^{1/2}.
\label{eq:phicore}
\end{equation}
For $r=\ds$, this is a fraction of order $(\ds/r_{\rm t})^{1/2}$ of the apsidal angle of a comb orbit that turns at $r_{\rm t}$, and of order $(\tilde\ell^2\ds/\rD)^{1/2}$ of the angle $\pi$ of the threshold orbit. Whatever the core does to this small angle is the same for all weakly bound levels and is absorbed into the constant $\nth$; by Eq.~\eqref{eq:dSdL}, the small angle also means that $\nth$ depends only weakly on $|\tilde\ell|$ (Sec.~\ref{sm:dipsc}).

\section{Coulomb attraction: protected orbits and their readout}
\label{sm:coulomb}

For the Coulomb attraction of Eq.~\eqref{eq:SVC}, the levels are known exactly, and the questions are which of them are immune to the core and how to extract $s$ from them with as few assumptions as possible. We first describe the classical orbits and identify those that never reach the core (Sec.~\ref{sm:orbits}). We then use the exact solution to derive the two readouts of the main text: the four-level formula, which is exact for the Coulomb levels (Sec.~\ref{sm:fourlevel}), and the model-independent estimate, which relies only on the symmetry between the chiralities (Sec.~\ref{sm:estimate}). Finally, we test both numerically against a hard core, screening gates, and the Berry curvature, and evaluate the measurement accuracy they require (Sec.~\ref{sm:coulombchecks}).

\subsection{Semiclassics: Kepler orbits and protected levels}
\label{sm:orbits}

The effective potential
\begin{equation}
\Veff(r)=-\frac{2\Ry\,\aB}{r}+\frac{\Ry\,\aB^2\tilde\ell^2}{r^2}
\end{equation}
vanishes at $r=\aB\tilde\ell^2/2$, decreases monotonically up to its minimum $-\Ry/\tilde\ell^2$ at $r=\aB\tilde\ell^2$, and rises toward zero beyond.

\emph{Kepler orbits.} An orbit of energy $E=-\Ry/\tilde n^2$, which defines $\tilde n$, turns where $\Veff=E$, i.e., at the two roots of
\begin{equation}
r^2-2\aB\tilde n^2r+\aB^2\tilde n^2\tilde\ell^2=0,
\end{equation}
which are the periapsis and the apoapsis [Eq.~\eqref{eq:turning}],
\begin{equation}
r_\pm=\aB\tilde n^2\Big[1\pm\sqrt{1-\tilde\ell^2/\tilde n^2}\,\Big].
\label{eq:Sturning}
\end{equation}
Their sum, the long axis $r_++r_-=2\aB\tilde n^2$, is fixed by the energy, and their product, $r_+r_-=\aB^2\tilde n^2\tilde\ell^2$, brings in the angular momentum. The radial action between them is $\pi\hbar(\tilde n-|\tilde\ell|)$ [Eq.~\eqref{eq:Scoulombaction}]. The quantization rule, Eq.~\eqref{eq:SBS}, then gives $\tilde n=n+|\tilde\ell|+\frac12$, and the derivative of the action with respect to $L=\hbar|\tilde\ell|$ at fixed energy gives, by Eq.~\eqref{eq:dSdL}, $\Delta\varphi=\pi$ for every orbit: the Kepler ellipse closes, whatever its shape. By Eq.~\eqref{eq:Ssplit}, the partners are therefore offset by exactly $2s$ in $\tilde n$. The levels with $n=0$ have the least radial excitation; at large $|\tilde\ell|$ their orbits are nearly circular, $(r_+-r_-)/(r_++r_-)=(|\tilde\ell|+\frac14)^{1/2}/\tilde n\to0$, and we call them circular orbits.

\emph{Periapsis.} Rationalizing the smaller root,
\begin{equation}
r_-=\frac{\aB\tilde\ell^2}{1+\sqrt{1-\tilde\ell^2/\tilde n^2}},
\end{equation}
and since the square root lies between 0 and 1,
\begin{equation}
\tfrac12\,\aB\tilde\ell^2<r_-\le\aB\tilde\ell^2.
\label{eq:rminus}
\end{equation}
Equivalently, a bound orbit has $\min\Veff\le E<0$, so that its periapsis lies between the zero and the minimum of $\Veff$. The upper bound is approached by circular orbits, $\tilde n\to|\tilde\ell|$, and the lower bound by the most eccentric orbits near threshold, $\tilde n\gg|\tilde\ell|$. Both bounds depend only on $\tilde\ell$, which is why the angular momentum alone decides whether an orbit reaches the core. The apoapsis, by contrast, is set by the energy, $\aB\tilde n^2\le r_+<2\aB\tilde n^2$.

\emph{Protected orbits.} By the lower bound of Eq.~\eqref{eq:rminus}, every orbit with $|\tilde\ell|>\ell_{\rm min}\equiv(2\ds/\aB)^{1/2}$ has its periapsis outside a core of radius $\ds$, whatever its $n$. The wave function still leaks into the classically forbidden region inside $r_-$, so that a margin is needed: the checks of Sec.~\ref{sm:coulombchecks} show that $|\ell|\ge\ell_{\rm min}+2$ suffices for an accuracy of $10^{-3}$ or better.

\emph{Unprotected orbits.} For $|\tilde\ell|<\ell_{\rm min}$, the eccentric orbits are needles whose periapsis lies inside the core. They sweep almost all of their angle there, so that they precess (Sec.~\ref{sm:bounce}), and their levels acquire quantum defects, as the low-$\ell$ Rydberg series of alkali atoms do~\cite{Gallagher1994}. A larger $n$ does not help: the time that the anyon spends near the core per radial period falls as $1/\tilde n^3$, but so does the level spacing, so that the core shifts every level of a given $\ell$ by nearly the same fraction of a spacing, as the statistics does. Only a larger $|\ell|$ keeps the orbit out of the core.

\subsection{Exact spectrum and the four-level readout}
\label{sm:fourlevel}

\emph{Exact solution.} With the Coulomb attraction, Eq.~\eqref{eq:Sradial} describes two-dimensional hydrogen threaded by a point flux, whose solutions are known in closed form~\cite{Yang1991,Lin1999} [Eq.~\eqref{eq:hydrogen}]:
\begin{equation}
E_{n,\ell}=-\frac{\Ry}{\tilde n^2},\qquad\tilde n=n+|\tilde\ell|+\tfrac12,\qquad R_{n,\ell}(r)\propto\rho^{|\tilde\ell|}e^{-\rho/2}L_n^{(2|\tilde\ell|)}(\rho),\qquad\rho=\frac{2r}{\aB\tilde n},
\label{eq:Shydrogen}
\end{equation}
where $L_n^{(\alpha)}$ are the generalized Laguerre polynomials. The semiclassical spectrum of Sec.~\ref{sm:orbits} is thus exact, and the levels depend on $n$ and $|\tilde\ell|$ only through $\tilde n$, which reflects the closure of the Kepler orbits. For $s\ge0$, the shells of equal $N=n+|\ell|$ split into a counterclockwise subshell ($\ell\ge0$) with $\tilde n=N+\frac12+s$ and a clockwise one ($\ell\le-1$) with $\tilde n=N+\frac12-s$.

\emph{Four-level formula.} The main text reads $s$ from four levels with the same $n$ [Eq.~\eqref{eq:fourlevel}],
\begin{equation}
s=\tfrac12+\frac{X_{n,\ell}-X_{n,-\ell-1}}{X_{n,\ell+1}-X_{n,\ell}+X_{n,-\ell-1}-X_{n,-\ell}},\qquad X_{n,\ell}\equiv\frac{1}{E_{n,\ell}},\qquad\ell\ge1.
\label{eq:Sfourlevel}
\end{equation}
To derive it, note that the four levels have $\tilde n=A+s$, $A+1+s$, $A-s$, and $A+1-s$ for $(n,\ell)$, $(n,\ell+1)$, $(n,-\ell)$, and $(n,-\ell-1)$, respectively, with $A=n+\ell+\frac12$. Since $X_{n,\ell}=-\tilde n^2/\Ry$,
\begin{align}
X_{n,\ell}-X_{n,-\ell-1}&=-\frac{(A+s)^2-(A+1-s)^2}{\Ry}=-\frac{(2s-1)(2A+1)}{\Ry},\\
X_{n,\ell+1}-X_{n,\ell}+X_{n,-\ell-1}-X_{n,-\ell}&=-\frac{(2A+1+2s)+(2A+1-2s)}{\Ry}=-\frac{2(2A+1)}{\Ry},
\end{align}
and their ratio is $s-\frac12$, for every $n$, every $\ell\ge1$, and every $s\in(-\frac12,\frac12]$. The four values of $\tilde n$ are placed symmetrically about $A+\frac12$, so that the ratio is exact whenever $X$ is a quadratic function of $\tilde n$; neither $\Ry$ nor the value of $n$ enters.

\emph{Requirements.} The formula needs energies measured from the dissociation threshold, and it assumes the $1/r$ form of the attraction: screening by gates closer than a few $r_+$ biases it (Sec.~\ref{sm:coulombchecks}). The estimate of the next subsection does not need the form of the potential.

\subsection{Exact structure beyond Coulomb: the model-independent estimate}
\label{sm:estimate}

When the attraction is not purely Coulomb, e.g., because gates screen it, Eq.~\eqref{eq:Sfourlevel} is no longer exact. One exact property survives for any $V(r)$: Eq.~\eqref{eq:Sradial} depends on $\ell$ only through $\tilde\ell^2$, so that the levels of both chiralities follow the same functions $E_n(|\tilde\ell|)$. The model-independent estimate of the main text uses only this property, applied to the circular orbits.

We write their energies as $E_{0,\ell}=f(|\tilde\ell|)$, and the rungs of the two ladders, $\hbar\omega_{|\ell|}^\pm\equiv E_{0,\pm(|\ell|+1)}-E_{0,\pm|\ell|}$, as $\hbar\omega_{|\ell|}^\pm=g(|\ell|\pm s)$, with $g(x)=f(x+1)-f(x)$. For protected orbits, $f$ and $g$ are smooth functions set by the long-range attraction alone. With the difference $\delta\omega_{|\ell|}=\omega_{|\ell|}^+-\omega_{|\ell|}^-$ and the mean $\bar\omega_{|\ell|}=(\omega_{|\ell|}^++\omega_{|\ell|}^-)/2$ of the two rungs, the estimate of the main text reads [Eq.~\eqref{eq:estimate}]
\begin{equation}
s\simeq\frac{\delta\omega_{|\ell|}+\delta\omega_{|\ell|+1}}{4(\bar\omega_{|\ell|+1}-\bar\omega_{|\ell|})}.
\label{eq:Sestimate}
\end{equation}
Expanding the four rungs about $\bar x=|\ell|+\frac12$ gives
\begin{equation}
\frac{\delta\omega_{|\ell|}+\delta\omega_{|\ell|+1}}{4(\bar\omega_{|\ell|+1}-\bar\omega_{|\ell|})}=s\Big[1+\Big(\frac1{12}-\frac{s^2}{3}\Big)\frac{g'''}{g'}+\dots\Big],
\label{eq:esterror}
\end{equation}
with the derivatives taken at $\bar x$. The curvature $g''$ cancels between the symmetric combinations, so that Eq.~\eqref{eq:Sestimate} becomes an equality whenever $g$ is a quadratic polynomial. Otherwise, its relative error comes from the third derivative and is small because $g$ varies slowly over one unit of $|\tilde\ell|$. For a power law $V\propto-r^{-\alpha}$ with $\alpha<2$, the circular orbits have $f\propto-|\tilde\ell|^{-p}$ with $p=2\alpha/(2-\alpha)$, so that $g'''/g'\simeq(p+2)(p+3)/\ell^2$ at large $|\ell|$. For Coulomb ($p=2$), $f=-\Ry/(|\tilde\ell|+\frac12)^2$ gives $g'''/g'\simeq20/(|\ell|+\frac32)^2$, i.e., an error of $1.3\%$ at $|\ell|=7$ for $s=1/3$, as found numerically (Table~\ref{tab:coulomb}).

The estimate assumes that no long-range term other than the statistics is odd in $\tilde\ell$. The Berry-curvature term (Sec.~\ref{sm:berry}) is such a term, but its effect, like the error of Eq.~\eqref{eq:esterror}, falls off as $1/\ell^2$, so that repeating the estimate for a few protected $|\ell|$ and extrapolating in $1/\ell^2$ removes both.

\subsection{Numerical checks}
\label{sm:coulombchecks}

\emph{Models.} We solve Eq.~\eqref{eq:Sradial} numerically for three models, which test the effects of the core, of screening, and of the Berry curvature, all with $s=1/3$:
\begin{itemize}
\item \emph{Core}: the Coulomb attraction of Eq.~\eqref{eq:SVC} with a hard wall at the core radius, i.e., the boundary condition $R(\ds)=0$, for $\ds/\aB=2$, 4, 8, 12, 20, and 28. The hard wall leaves the long-range motion untouched; the levels of both chiralities still follow one function $E_n(|\tilde\ell|)$, but the Coulomb degeneracy in $\tilde n$ is lifted for the orbits that reach the wall.
\item \emph{Screening}: the dual-gate potential of Eq.~\eqref{eq:Sdual} with the hard wall at $\ds=12\,\aB$, the value for twisted MoTe$_2$, and gate distances $d=\infty$, $4r_+$, $3r_+$, and $2r_+$, where $r_+=82.9\,\aB$ is the apoapsis of the circular orbit $(n,\ell)=(0,7)$ [Eq.~\eqref{eq:Sturning}]. We evaluate the image sum by averaging consecutive partial sums for $r<2d$ and use the rapidly converging Bessel series for $r\ge2d$.
\item \emph{Berry curvature}: the term $\frac12\Omega(V'/r)\tilde\ell=\Omega\Ry\,\aB\tilde\ell/r^3$ of Sec.~\ref{sm:berry}, added in first-order perturbation theory to the exact levels of the circular orbits, Eq.~\eqref{eq:Shydrogen} with $n=0$,
\begin{equation}
\delta E_{0,\ell}=\Omega\Ry\,\aB\,\tilde\ell\,\langle r^{-3}\rangle,\qquad\langle r^{-3}\rangle=\frac{8}{\aB^3\tilde n^3(2|\tilde\ell|+1)(2|\tilde\ell|)(2|\tilde\ell|-1)},
\label{eq:Sberry1}
\end{equation}
with $\Omega/\aB^2=2.1$, our estimate for twisted MoTe$_2$ ($\Omega\approx12~{\rm nm}^2$ and $\aB\approx2.4$~nm). We omit the wall at $12\,\aB$ here: it shifts the levels used, $7\le|\ell|\le11$, by less than $3\times10^{-4}$ of a level spacing.
\end{itemize}

\emph{Method.} In units of $\aB$ and $\Ry$, and with $r=e^t$, Eq.~\eqref{eq:Sradial} becomes $-d^2R/dt^2+[\tilde\ell^2+r^2V(r)]R=Er^2R$. We discretize it on a uniform grid in $t$ between the wall and an outer radius $R_{\max}$, with $R=0$ at both ends, which gives a symmetric tridiagonal generalized eigenvalue problem for the lowest levels of each $\ell$. We use $16\,000$--$20\,000$ grid points and $R_{\max}=4\times10^3$--$2\times10^4\,\aB$, more than 30 times the largest apoapsis involved. Doubling the number of grid points changes the readouts by less than $10^{-7}$, and for the pure Coulomb attraction with the wall at $12\,\aB$, Eq.~\eqref{eq:Sfourlevel} returns $s=0.33332$ at $|\ell|=7$.

\emph{Core.} For $\ds/\aB$ between 2 and 28, the offset of $\tilde n\equiv(\Ry/|E_{n,\ell}|)^{1/2}$ between the partners $(n,\pm\ell)$ reproduces $2s$ to within $0.05\%$ for circular orbits ($n=0$) and $0.2\%$ for $n=4$ once $|\ell|\ge\ell_{\rm min}+2$, and to about $2\%$ and $5\%$ for $|\ell|$ one unit smaller. The four-level formula, Eq.~\eqref{eq:Sfourlevel}, is even less sensitive to the core: it returns $s$ to within $0.006\%$ ($n=0$) and $0.03\%$ ($n=4$) for $|\ell|\ge\ell_{\rm min}+2$, and to $0.2\%$ and $0.4\%$ one unit lower.

\begin{table}[t]
\caption{Readouts of $s=1/3$ from the circular orbits, by the four-level formula, Eq.~\eqref{eq:Sfourlevel}, applied to the levels $(0,\pm|\ell|)$ and $(0,\pm(|\ell|+1))$, and by the estimate, Eq.~\eqref{eq:Sestimate}, applied to the rungs at $|\ell|$ and $|\ell|+1$ (models of Sec.~\ref{sm:coulombchecks}). Top: Coulomb attraction with a hard wall at $12\,\aB$ and dual gates at a distance $d$, in units of the apoapsis $r_+=82.9\,\aB$ of the orbit $(0,7)$, for $|\ell|=7$. Bottom: Coulomb attraction with the Berry-curvature term estimated for twisted MoTe$_2$ added to first order; the last row extrapolates linearly in $\bar\ell^{-2}$ over $|\ell|=7$--9, with $\bar\ell$ the mean $|\ell|$ of the levels used, $|\ell|+\frac12$ and $|\ell|+1$, respectively.}
\label{tab:coulomb}
\begin{ruledtabular}
\begin{tabular}{lcc}
 & Eq.~\eqref{eq:Sfourlevel} & Eq.~\eqref{eq:Sestimate}\\
\hline
$d=\infty$ & 0.3333 & 0.3376\\
$d=4r_+$ & 0.3350 & 0.3376\\
$d=3r_+$ & 0.3363 & 0.3375\\
$d=2r_+$ & 0.3415 & 0.3375\\
\hline
Berry, $|\ell|=7$ & 0.3524 & 0.3670\\
Berry, $|\ell|=8$ & 0.3482 & 0.3598\\
Berry, $|\ell|=9$ & 0.3452 & 0.3547\\
Berry, extrapolated & 0.3332 & 0.3327\\
\end{tabular}
\end{ruledtabular}
\end{table}

\emph{Screening.} As the gates approach, Eq.~\eqref{eq:Sfourlevel}, which assumes the $1/r$ form, drifts, by $2.4\%$ at $d=2r_+$, whereas Eq.~\eqref{eq:Sestimate} returns $s\simeq0.3375$ for every $d$ down to $2r_+$ (Table~\ref{tab:coulomb}). Its residual error is the third-derivative term of Eq.~\eqref{eq:esterror}, and extrapolating the estimate linearly in $(|\ell|+1)^{-2}$ over $|\ell|=7$--9 returns $0.3335$--$0.3336$ for gates at $3r_+$ or farther. At $d=2r_+$, the largest orbits used, whose apoapses reach $d$, are screened appreciably, and the extrapolation fails.

\emph{Berry curvature.} The Berry-curvature term shifts the readouts by $6\%$ [Eq.~\eqref{eq:Sfourlevel}] and $10\%$ [Eq.~\eqref{eq:Sestimate}] at $|\ell|=7$, and the extrapolation in $1/\ell^2$ removes the shift to within $0.2\%$ (Table~\ref{tab:coulomb}).

\emph{Measurement errors.} The four-level formula needs energies measured from the dissociation threshold, whereas the estimate of Eq.~\eqref{eq:Sestimate} uses only differences of measured frequencies and needs no reference. In the protocol of the main text, $E_{0,\pm|\ell|}=E_{0,0}+\sum_{k<|\ell|}\hbar\omega_k^\pm$, so that two kinds of error enter Eq.~\eqref{eq:Sfourlevel}. We evaluate them with the exact levels of Eq.~\eqref{eq:Shydrogen} and $\Ry=6.7$~meV, the value for twisted MoTe$_2$, for which the four levels used at $|\ell|=7$ lie between 86 and 130~$\mu$eV below threshold. An error in $E_{0,0}$ shifts all four energies alike, and the formula is nearly insensitive to it: a common error of $+10$ or $-50~\mu$eV changes $s$ by only $+0.1\%$ or $-0.1\%$. Errors in the lines, by contrast, enter fully. If every line has an independent error of 10~MHz rms and $E_{0,0}$ is known, both readouts at $|\ell|=7$ determine $s$ to $0.9\%$; here and below, percentages refer to $s=1/3$, i.e., $1\%$ is an absolute error of $0.003$. The extrapolation in $1/\ell^2$ over $|\ell|=7$--9 that removes the Berry-curvature shift amplifies these errors to $3.9\%$ [Eq.~\eqref{eq:Sfourlevel}] and $5.9\%$ [Eq.~\eqref{eq:Sestimate}], so that $1\%$ after the extrapolation requires lines known to $2.6$ and $1.7$~MHz rms, respectively. Correlated calibration errors, weighting, and a global fit of all lines can change these numbers.

\section{Dipolar attraction: the universal law near threshold}
\label{sm:dipolar}

With a single close gate, the attraction of Eq.~\eqref{eq:Ssingle} decays as $1/r^3$, no centrifugal wall keeps the orbits out of the core, and every bound orbit bounces off it (Sec.~\ref{sm:bounce}). The main text nevertheless reads $s$ from the dipolar levels, through the universal law of Eq.~\eqref{eq:dipolar}. We first derive this law semiclassically: we define the scales and the three groups of levels (Sec.~\ref{sm:dipscales}) and obtain the law and its leading correction from the Bohr--Sommerfeld rule (Sec.~\ref{sm:dipsc}). We then show that the law is the exact structure of the solution for a small core and draw its consequences for the fit (Sec.~\ref{sm:dipexact}). Finally, we test the law and the fit numerically for a pure dipolar attraction with a hard core (Sec.~\ref{sm:dipolarfit}) and evaluate the protocol for twisted MoTe$_2$ with the full single-gate potential (Sec.~\ref{sm:mote2dip}).

\subsection{Semiclassics: scales and the three groups of levels}
\label{sm:dipscales}

Beyond $\dg$, the attraction is $-C_3/r^3$. It equals the confinement energy $\hbar^2/2\mu r^2$ at the radius $\rD$, which, with the corresponding energy $\ED$, sets the scales of the dipolar problem:
\begin{equation}
\rD=\frac{2\mu C_3}{\hbar^2}=\frac{4\dg^2}{\aB},\qquad\ED=\frac{\hbar^2}{2\mu\rD^2}=\Ry\Big(\frac{\aB}{2\dg}\Big)^4.
\end{equation}
In these units, the radial motion outside the core,
\begin{equation}
\frac{p_r^2}{\hbar^2}=\frac{\rD}{r^3}-\frac{\tilde\ell^2}{r^2}-\frac{\eta}{\rD^2},\qquad\eta\equiv\frac{|E|}{\ED},
\label{eq:dipolarpr}
\end{equation}
depends only on $\eta$ and $|\tilde\ell|$. The centrifugal term wins beyond $\rD/\tilde\ell^2$, where it forms a barrier, and a level of binding energy $|E|$ turns at $r_{\rm t}=\rD\eta^{-1/3}$ unless the barrier stops it first. For a hard core of radius $\ds$, about $\lfloor(2/\pi)(\rD/\ds)^{1/2}-|\tilde\ell|\rfloor$ levels are bound for each $\ell$ (Sec.~\ref{sm:dipexact}). Their outer turning points sort them into the three groups of the main text:
\begin{itemize}
\item \emph{shallow} levels reach the barrier, $r_{\rm t}\gtrsim\rD/\tilde\ell^2$, i.e., $|E|\lesssim\tilde\ell^6\ED$;
\item \emph{comb} levels turn in the dipolar region, $\ds\ll r_{\rm t}\ll\rD/\tilde\ell^2$;
\item \emph{core} levels turn near or inside the core, $r_{\rm t}\lesssim\ds$.
\end{itemize}

\subsection{Semiclassics: the universal law and its leading correction}
\label{sm:dipsc}

\emph{Splitting the action.} If the core is small compared with the barrier radius, $\ds\ll\rD/\tilde\ell^2$, there is a window of radii, $\ds\ll r\ll\min(\rD/\tilde\ell^2,r_{\rm t})$, in which neither the binding nor the centrifugal energy matters. We split the action at an arbitrary radius $r_{\rm m}$ in this window. Inside $r_{\rm m}$, the orbit coincides with the zero-energy orbit without centrifugal term, which has $p_r^{(0)}=\hbar(\rD/r^3)^{1/2}$ outside the core. This reference orbit extends to infinity, but its action converges, because $\int^\infty r^{-3/2}dr$ is finite. Its total action defines $\nth$,
\begin{equation}
S^{(0)}\equiv\int_{\rm core}^{\infty}p_r^{(0)}\,dr\equiv\pi\hbar\big(\nth+\tfrac12\big),
\label{eq:Snth}
\end{equation}
and contains all the physics of the core. Outside $r_{\rm m}$, a bound orbit is instead turned back by its binding energy and by the barrier, and its action falls short of that of the reference orbit by $\pi\hbar\,\Theta$. In terms of $\rho=r/\rD$ and the outer turning point $\rho_{\rm t}$ of Eq.~\eqref{eq:dipolarpr},
\begin{equation}
\pi\Theta\equiv\int_0^{\rho_{\rm t}}\Big[\rho^{-3/2}-\big(\rho^{-3}-\tilde\ell^2\rho^{-2}-\eta\big)^{1/2}\Big]d\rho+2\rho_{\rm t}^{-1/2},
\label{eq:thetasc}
\end{equation}
where the last term is the reference action beyond $\rho_{\rm t}$. Near the center, the integrand grows only as $\tilde\ell^2\rho^{-1/2}/2$, the effect of the centrifugal term on the inner orbit, so that the lower limit can be taken to zero; this counts the centrifugal term also inside the core, which is the leading correction discussed below. The total action is then $S=\pi\hbar(\nth+\frac12)-\pi\hbar\Theta$, and the Bohr--Sommerfeld rule $S=\pi\hbar(n+\frac12)$ gives the universal law of the main text [Eq.~\eqref{eq:dipolar}],
\begin{equation}
\nth-n=\Theta\big(\eta_{n,\ell},|\tilde\ell|\big),\qquad\eta_{n,\ell}\equiv\frac{|E_{n,\ell}|}{\ED},
\label{eq:Sdipolar}
\end{equation}
independently of $r_{\rm m}$: $\nth-n$ is the number of half wavelengths that the binding energy and the barrier remove from the outer end of the reference wave.

\emph{Limits.} At threshold, $\eta=0$, the orbit ends at the barrier, $\rho_{\rm t}=1/\tilde\ell^2$, and Eq.~\eqref{eq:thetasc} gives exactly $\Theta(0,|\tilde\ell|)=|\tilde\ell|$. The bound levels of a fixed $\ell$ are therefore those with $\nth-n>|\tilde\ell|$, and the thresholds of the partners are offset by $2s$. The threshold orbit is the cardioid $r=(\rD/\tilde\ell^2)\cos^2(\varphi/2)$, which sweeps $\Delta\varphi=\pi$ from the center to the barrier. Deep in the comb, $\eta\gg\tilde\ell^6$, the centrifugal term is small, and
\begin{equation}
\Theta\simeq0.713\,\eta^{1/6}+0.387\,\tilde\ell^2\eta^{-1/6},
\label{eq:thetadeep}
\end{equation}
where $0.713=3J_3/\pi$, with $J_3=\Gamma(\frac56)\Gamma(\frac12)/3\Gamma(\frac43)\simeq0.747$. The leading term gives the LeRoy--Bernstein law $|E|\simeq7.6\,\ED(\nth-n)^6$~\cite{LeRoyBernstein1970}, which all $\ell$ share and which is nearly blind to $s$.

\emph{Role of the apsidal angle.} The reference action does not depend on $\tilde\ell$, so that differentiating $S$ with respect to $L=\hbar|\tilde\ell|$, as in Eq.~\eqref{eq:dSdL}, gives $\partial\Theta/\partial|\tilde\ell|\simeq\Delta\varphi/\pi$, the angle swept outside the core. It equals 1 at threshold and $0.77\,|\tilde\ell|\eta^{-1/6}$ deep in the comb: a comb orbit turns well before the barrier and sweeps a small angle. A comb orbit does sweep a part of its angle inside the core, where the dipolar law fails, but only the small part of Eq.~\eqref{eq:phicore}, and whatever the core does to it is absorbed into $\nth$.

\emph{Window.} The construction requires a window between the core and the barrier, $\tilde\ell^2\ds/\rD\ll1$. For $\dg\sim\ds$, this reads $\tilde\ell^2\aB/4\ds\ll1$, i.e., heavy anyons, $\ds/\aB=2\Ry/W\gg\tilde\ell^2/4$, with $W$ the anyon bandwidth. In this limit, $\nth$ is the same for all levels and both partners: the reference orbit that defines it knows nothing about $\tilde\ell$.

\emph{Dependence of $\nth$ on $\tilde\ell$.} Corrections to this limit make $\nth$ depend weakly on $\tilde\ell$, in two distinct ways. (i)~Within Eq.~\eqref{eq:Sradial}, the core region sees $\tilde\ell$ through the centrifugal term, which is small there but not zero. Extending the outer integral of Eq.~\eqref{eq:thetasc} to $\rho=0$ treats this term as if it acted inside the core. For a hard wall at $r_{\rm c}$, undoing this adds to the action
\begin{equation}
\int_0^{r_{\rm c}}\big(p_r^{(0)}-p_r\big)\,dr\simeq\hbar\tilde\ell^2\Big(\frac{r_{\rm c}}{\rD}\Big)^{1/2},
\label{eq:Scorr}
\end{equation}
since $p_r^{(0)}-p_r\simeq\hbar\tilde\ell^2/2(\rD r)^{1/2}$ at small $r$, and thus shifts $\nth$ by $c\,\tilde\ell^2$, with $c=(r_{\rm c}/\rD)^{1/2}/\pi$. Consistently with Eq.~\eqref{eq:dSdL}, the derivative of this shift with respect to $L=\hbar|\tilde\ell|$ is the small angle $\varphi(r_{\rm c})$ of Eq.~\eqref{eq:phicore}: the weak dependence of $\nth$ on $|\tilde\ell|$ is the counterpart of the small angle swept inside the core. For a general core, $c$ is of order $(\ds/\rD)^{1/2}/\pi$, and the corrections form a series in $\tilde\ell^2$: they depend on $|\tilde\ell|$ but not on the chirality, and they vanish as the core shrinks compared with $\rD$. The values of $\nth$ for $\ell=+1$ and $-1$ then differ by $4sc$. (ii)~A dependence on the sign of $\tilde\ell$ cannot arise from Eq.~\eqref{eq:Sradial}, which contains only $\tilde\ell^2$. It requires physics outside it: the Berry curvature of the anyon band, whose term is steepest at the core edge and shifts $\nth$ by an amount linear in $\tilde\ell$ (Sec.~\ref{sm:berry}), and chiral interactions at the lattice scale, which a host that breaks time reversal allows and whose size we do not estimate. Unlike the even corrections, these odd ones do not vanish as the core shrinks compared with $\rD$, so that for small cores they dominate. Altogether, $\nth\simeq\nth^{(0)}+a\,\tilde\ell+c\,\tilde\ell^2$, where $a$ comes only from physics outside Eq.~\eqref{eq:Sradial}. A separate $\nth$ for each partner absorbs both corrections; with the partners $\ell=\pm2$ also measured, a fit of $\nth^{(0)}$, $a$, and $c$ to the four series would test this form.

\subsection{Exact solution: quantum-defect theory}
\label{sm:dipexact}

Although derived semiclassically, Eq.~\eqref{eq:Sdipolar} is the exact structure of the solution for a small core: it is the quantum-defect theory of molecules near dissociation~\cite{GribakinFlambaum1993,Gao1998,Gao2001}, here for a non-integer angular momentum. In the variable $x=\ln r$ of Eq.~\eqref{eq:A1}, the radial equation outside the core reads
\begin{equation}
\frac{d^2R}{dx^2}=\Big[\tilde\ell^2+\eta\,\frac{r^2}{\rD^2}-\frac{\rD}{r}\Big]R.
\label{eq:Sdipx}
\end{equation}

\emph{Outer solution.} Let $R_{\rm out}$ be the solution that decays as $r\to\infty$. Where $\tilde\ell^2$ and $\eta r^2/\rD^2$ are negligible against $\rD/r$, i.e., in the window $r\ll\min(\rD/\tilde\ell^2,r_{\rm t})$, the variable $y=2(\rD/r)^{1/2}$ turns the equation into Bessel's equation of order zero, $y^2R''+yR'+y^2R=0$. There,
\begin{equation}
R_{\rm out}\propto\cos(\pi\Theta)J_0(y)+\sin(\pi\Theta)Y_0(y)\simeq\Big(\frac{2}{\pi y}\Big)^{1/2}\cos\Big(y-\frac\pi4-\pi\Theta\Big),
\label{eq:A2}
\end{equation}
which defines $\Theta(\eta,|\tilde\ell|)$ modulo 1, the branch being fixed by continuity from $\Theta(0,0)=0$. In words, $\pi\Theta$ is the phase that $R_{\rm out}$ lacks compared with the zero-energy, barrier-free solution $J_0(y)$.

\emph{Inner solution.} In the window, the solution is also that of a zero-energy orbit without centrifugal term. Whatever its interaction, the core fixes only the logarithmic derivative of the wave function at the inner edge of the window, and this derivative is independent of the energy for $|E|\ll C_3/\ds^3$. In the window, the solution thus reads
\begin{equation}
R_{\rm in}\propto\cos(\pi\nth)J_0(y)+\sin(\pi\nth)Y_0(y),
\end{equation}
which defines $\nth$ exactly, with the same value for all shallow and comb levels of small $|\ell|$, up to the weak dependence on $\tilde\ell$ discussed in Sec.~\ref{sm:dipsc}. For a hard wall at $r_{\rm c}$, the node at $y_{\rm c}=2(\rD/r_{\rm c})^{1/2}\gg1$ gives
\begin{equation}
\nth=\frac{2}{\pi}\Big(\frac{\rD}{r_{\rm c}}\Big)^{1/2}-\frac34.
\label{eq:Snthwall}
\end{equation}

\emph{Matching.} The two forms agree only if $\Theta=\nth$ modulo 1; counting the nodes fixes the integer, which gives Eq.~\eqref{eq:Sdipolar}, independently of the matching radius. The semiclassical $\Theta$ of Eq.~\eqref{eq:thetasc} is exact in two limits. At threshold, $R_{\rm out}$ is the Bessel function $J_{2|\tilde\ell|}(y)$, whose asymptotic form gives $\Theta(0,|\tilde\ell|)=|\tilde\ell|$, and for $\eta\gg\tilde\ell^6$, the WKB phase from $r_{\rm t}$ reproduces Eq.~\eqref{eq:thetadeep}. In between, semiclassics is off by up to about $0.03$, so that we compute $\Theta$ numerically (Sec.~\ref{sm:dipolarfit}). For a hard wall, the large-order expansion of the zeros of $J_{2|\tilde\ell|}(y)$ also reproduces the shift $\tilde\ell^2(r_{\rm c}/\rD)^{1/2}/\pi$ of $\nth$ found in Sec.~\ref{sm:dipsc}.

\emph{Consequences for the fit.} The values of $\nth$ for the partners differ, by $4sc$ through the centrifugal term and by a chirality-odd amount through the Berry curvature and the core (Sec.~\ref{sm:dipsc}). The offset of the thresholds of the partners therefore contains both $2s$ and this difference, and $\Theta(0,|\tilde\ell|)=|\tilde\ell|$ alone cannot separate them. Since a constant shift of $\Theta$ within a series is absorbed into its $\nth$, the information on $s$ lies in how the sensitivity $\partial\Theta/\partial|\tilde\ell|\simeq\Delta\varphi/\pi$ varies from level to level within each series, from nearly zero deep in the comb to 1 at threshold. The deep comb levels, nearly blind to $s$, fix $\ED$, the reference energy $E_{0,0}$, the labels $n$, and $\nth$ for each partner; the least-bound levels then deviate from each partner's comb by an amount set by $|\tilde\ell|=1\pm s$. Counting unknowns, the fit needs at least five levels, at least two per partner, with appreciably different sensitivities. The construction also assumes a single, nonresonant channel: the logarithmic derivative at the inner edge of the window must be real and independent of energy, which fails near a resonance of the core or when a decay channel of the pair is open.

\subsection{Numerical check: pure dipolar attraction with a hard core}
\label{sm:dipolarfit}

\emph{Model and method.} We take the pure dipolar attraction, $V=-C_3/r^3$, outside a hard wall at $r_{\rm c}=\rD/400$, i.e., with $R(r_{\rm c})=0$, so that $\tilde\ell^2r_{\rm c}/\rD\le0.005$ for $|\ell|\le1$, and $s=1/3$. We compute the levels of $\ell=\pm1$ and $\pm2$ on the logarithmic grid of Sec.~\ref{sm:coulombchecks}, with $16\,000$ points and $R_{\max}=10^3\rD$; quadrupling the number of points changes them by less than $4\times10^{-4}$. The partners bind 11 ($\ell=1$), 12 ($\ell=-1$), 10 ($\ell=2$), and 11 ($\ell=-2$) levels. We compute the exact $\Theta(\eta,|\tilde\ell|)$ by integrating Eq.~\eqref{eq:Sdipx} inward, from the decaying solution beyond the outer turning point to $r=10^{-4}\rD$, and by matching the result there to the Bessel functions $J_{2|\tilde\ell|}(y)$ and $Y_{2|\tilde\ell|}(y)$, which have the asymptotic form of Eq.~\eqref{eq:A2}.

\emph{The universal law.} For each $\ell$, $n+\Theta(\eta_{n,\ell},|\tilde\ell|)$ is the same, to within $2\times10^{-3}$, for all levels within $10^5\ED$ of threshold, which turn beyond about nine core radii. The four constants, $12.010$, $11.989$, $12.068$, and $12.026$ for $\ell=1$, $-1$, $2$, and $-2$, differ by the leading correction of Sec.~\ref{sm:dipsc}: subtracting $\tilde\ell^2(r_{\rm c}/\rD)^{1/2}/\pi$ brings all levels within $3\times10^4\ED$ of threshold to $11.9815$, to within $5\times10^{-4}$. Equation~\eqref{eq:Snthwall} gives $11.982$; the next term of the asymptotic expansion, $-1/8\pi y_{\rm c}=-0.001$, accounts for the difference. Deeper levels, which turn within a few core radii, deviate by up to $0.7$. The slope $\partial\Theta/\partial|\tilde\ell|$ of the exact $\Theta$ follows the apsidal angle $\Delta\varphi/\pi$ of the classical dipolar orbit to within $3\%$ at $\eta=1$ and $0.1\%$ for $\eta\ge100$: the least-bound levels carry $s$, and the deep comb levels hardly do.

\emph{The fit.} We fit the seven levels within $10^5\ED$ of threshold, three of $\ell=+1$ and four of $\ell=-1$, as the protocol of the main text would: in energy units, with equal weights, and with $s$, $\ED$, a common reference energy, and separate values of $\nth$ for the partners as unknowns. None of these levels is shallow by the criterion of Sec.~\ref{sm:dipscales} (the least-bound ones have $\eta=190$ and $2.2$, whereas $\tilde\ell^6=5.6$ and $0.09$), but their sensitivity $\partial\Theta/\partial|\tilde\ell|$ rises toward threshold from $0.19$ to $0.43$ ($\ell=+1$) and from $0.09$ to $0.44$ ($\ell=-1$), which is what the fit exploits. The fit returns $s=0.3327$ with an rms residual of $0.15\,\ED$. Minimized over the other four unknowns, the rms residual has a single minimum as a function of $s$ and grows by about $2.6\,\ED$ per change of $0.01$ in $s$; for independent errors of $1\,\ED$ on each line, $s$ is determined to $\pm0.0014$. Omitting any one line gives $s$ between $0.3326$ and $0.3340$, with uncertainties up to $\pm0.006$ for the same errors when one of the deepest levels, which fix $\ED$, is omitted. Wrong assignments of the radial labels, e.g., after an unnoticed missing level, raise the rms residual to $40$--$1400\,\ED$ and are thus easily recognized. An energy dependence of the core phase that the fit does not model biases $s$: a drift of both values of $\nth$ by $0.005$ across the window shifts $s$ by $-1.7\%$ and raises the rms residual to $1.3\,\ED$, and drifts of $\pm0.02$ of opposite sign for the two partners ruin the fit (rms residual $16\,\ED$). Assuming instead a common $\nth$ returns $s\simeq0.30$, whatever the energy window: a shift $c\,\tilde\ell^2$ of $\nth$, with $c=(r_{\rm c}/\rD)^{1/2}/\pi=0.016$, makes the two values of $\nth$ differ by $4sc=0.021$, about 3\% of $2s$, which the fit amplifies to a 10\% bias in $s$, because the comb levels depend only weakly on $|\tilde\ell|$. Adding the deeper levels, which turn within a few core radii, degrades the fit with separate values of $\nth$ to $s=0.325$.

\subsection{Application to twisted \texorpdfstring{MoTe$_2$}{MoTe2}}
\label{sm:mote2dip}

\emph{Model.} We take the full single-gate potential of Eq.~\eqref{eq:Ssingle} with $\dg=30$~nm and the parameters of the main text, $\aB=2.38$~nm and $\Ry=6.7$~meV, a hard wall at $\ds=29.1$~nm, and $s=1/3$, and solve Eq.~\eqref{eq:Sradial} on the logarithmic grid of Sec.~\ref{sm:coulombchecks}, with $24\,000$ points and $R_{\max}=300\,\rD$. Then $\rD\simeq1.5~\mu$m and $\ED\simeq17$~neV.

\begin{table}[t]
\caption{Bound levels of the partners $\ell=\pm1$ for the single-gate protocol in twisted MoTe$_2$ (model of Sec.~\ref{sm:mote2dip}): binding energies and outer turning points.}
\label{tab:mote2}
\begin{ruledtabular}
\begin{tabular}{ccc}
$\ell$ & $|E|$ ($\mu$eV) & $r_{\rm t}$ (nm)\\
\hline
$-1$ & 107, 10.4, 0.15 & 70, 169, 671\\
$+1$ & 90, 6.5 & 72, 185\\
\end{tabular}
\end{ruledtabular}
\end{table}

\emph{Results.} The partners $\ell=-1$ and $+1$ bind only three and two levels (Table~\ref{tab:mote2}). Their lowest levels turn at about $70$~nm, where the potential has not yet reached its dipolar form, so that each partner has a single comb level. Unless $\ED$ and $E_{0,0}$ are known independently, this is too few to fix them and the two values of $\nth$, whose difference, $4s(\ds/\rD)^{1/2}/\pi\simeq0.06$, is about 9\% of $2s$. Moreover, the features that carry $s$ are small: the extra $\ell=-1$ level is bound by only $0.15~\mu$eV, and the second levels of the partners differ by $4~\mu$eV (1~GHz). They must be resolved to $\sim0.1~\mu$eV on transitions of order meV from the deep ground state, and the far gate must lie beyond $\rD/\tilde\ell^2\simeq3~\mu$m. The dipolar protocol thus calls for a system with more bound levels and is far more demanding than the Coulomb one.

\section{Why a finite mass matters: anyons in a Landau level}
\label{sm:landau}

The protocols of the main text rely on the kinetic energy of the anyons, which supplies the centrifugal term and, with it, a second chirality. To show why this matters, we contrast it with dispersionless anyons in a Landau level, the setting of earlier proposals: there the statistics also shifts the levels, but the shift has no internal reference (Secs.~\ref{sm:LLL} and \ref{sm:noref}), which is the common limitation of those proposals (Sec.~\ref{sm:proposals}) and which a finite mass removes (Sec.~\ref{sm:finitemass}).

\subsection{Orbitals around a flux in the lowest Landau level}
\label{sm:LLL}

In a Landau level, the anyon bands are flat, and the kinetic energy is quenched. The guiding-center coordinates of an anyon of charge $Q_+e$ obey $[X,Y]=\pm ib^2$, with $b=(\hbar/Q_+eB)^{1/2}$. Around a static center carrying the flux $2\pi s$, the orbitals of the lowest Landau level are
\begin{equation}
\psi_{\tilde\ell}\propto r^{\tilde\ell}e^{i\ell\varphi}e^{-r^2/4b^2},\qquad\tilde\ell=\ell+s\ge0,
\end{equation}
which exist only for $\tilde\ell\ge0$: there is one level per $\ell$, a single chirality, and no radial quantum number. For a rotationally symmetric potential weaker than the gap, these orbitals are exact eigenstates. They are rings with $\langle r^2\rangle=2b^2(\tilde\ell+1)$ and energies $E_{\tilde\ell}=\langle\psi_{\tilde\ell}|V|\psi_{\tilde\ell}\rangle$; for the Coulomb attraction,
\begin{equation}
E_{\tilde\ell}=-\frac{Q_+Q_-e^2}{\varepsilon b}\,\frac{\Gamma(\tilde\ell+\frac12)}{\sqrt2\,\Gamma(\tilde\ell+1)} .
\label{eq:B1}
\end{equation}

\subsection{Why the shift lacks a reference}
\label{sm:noref}

The statistics shifts the rings, but the shift has no internal reference: only one side of $\tilde\ell$ is sampled, and a shift of the sampling points can be traded for a change of $V$. To see this concretely, note that Eq.~\eqref{eq:B1} gives
\begin{equation}
E_{\tilde\ell}^{-2}\propto\tilde\ell+\tfrac14+O(1/\tilde\ell),
\end{equation}
so that $s+\frac14$ is the intercept of $E_{\tilde\ell}^{-2}$ plotted against $\ell$. Every effect that changes the levels at relative order $1/\tilde\ell$ shifts this intercept. A charge of the anyon spread over a mean-square radius $w^2$ strengthens the attraction at distance $r$ by the factor $1+w^2/4r^2$ and shifts the intercept by $-w^2/4b^2$; a height $z$ of the impurity above the layer weakens it by $1-z^2/2r^2$ and shifts the intercept by $+z^2/2b^2$. At $\nu=1/3$, where $b^2$ is three times the square of the electron magnetic length $l_B$, a radius $w=l_B$ shifts $s$ by $-0.08$. A neutral pair is worse: its separation is fixed by its momentum, $|\mathbf r|=b^2|\mathbf K|$, and it drifts as a dipole~\cite{KallinHalperin1984,GMP1986}, so that the two anyons never encircle each other.

\subsection{Existing proposals}
\label{sm:proposals}

Proposals for Landau levels read the statistical shift from the size of such rings: from the pair correlation of two impurity atoms that bind quasiholes in a rotating atomic gas~\cite{Zhang2014}, from the mean-square radius of an expanding atomic cloud with pinned quasiholes~\cite{Umucalilar2018}, from the radii of tunneling resonances around a charged impurity~\cite{Papic2018}, or from the density of impurity atoms bound to quasiholes~\cite{Grass2020}. All of them rely on the lowest-Landau-level relation between size and angular momentum. Because they sample a single chirality, they also need a calculated or separately measured reference, so that any effect that changes the rings at the same order shifts the inferred $s$.

For neutral anyons in quantum spin liquids, spectroscopic proposals read the statistics from the threshold of the two-anyon continuum~\cite{Morampudi2017}, from nonlinear pump--probe response~\cite{McGinley2024}, or from two-dimensional coherent spectroscopy, which also reaches nontrivial fusion channels~\cite{Kirchner2025}. These probe many-anyon continua, whereas here a bound pair supplies its own reference through its two chiral series.

\subsection{Finite mass}
\label{sm:finitemass}

With a finite mass, by contrast, every rotationally symmetric effect, namely the potential and its screening, the size of the anyon, the height of the impurity, and the core, enters through the functions $E_n(|\tilde\ell|)$, which both chiralities share. The counter-rotating series supply the reference, and the offset $2s$ is measured rather than fitted.

The Berry curvature $\Omega$ of the anyon band connects the two limits. Its term $\frac12\Omega(V'/r)\tilde\ell$ in $\Veff$ acts like a shift of $\tilde\ell$ by $\mu\Omega rV'/2\hbar^2$ (Sec.~\ref{sm:berry}), of order $\Omega\mu|V|/\hbar^2$. A Landau level is the limit of a flat band, $\mu\to\infty$, with $\Omega=b^2$, in which this term dominates and only one chirality survives. The advantage of a finite mass therefore requires $\Omega\mu|V|/\hbar^2\ll1$.

\section{Minimal Abelian order at half filling}
\label{sm:minimalorder}

For the non-Abelian candidates at $\nu=1/2$, the mutual braiding phase $2\pi s$ of two charge-$e/4$ anyons satisfies $4s\in\mathbb{Z}$. The main text uses this property as evidence for a non-Abelian order. Here we show that any Abelian topological order with $\sigma_{xy}=1/2$ and $4s\in\mathbb{Z}$ contains at least 64 anyons, far more than the six of the minimal non-Abelian candidates; here and in the main text, anyons are counted modulo the electron. Our argument follows the strategy of Ref.~\cite{Cheng2025}.

\emph{Notation.} The anyons form a finite Abelian group $\mathcal{A}$ under fusion. We denote the charge of an anyon $a$ by $Q(a)$, its topological spin by $h_a$, and the mutual statistics of anyons $a$ and $b$ by $2\pi B(a,b)$, with $B(a,b)$ defined mod 1 and $B(a,a)=2h_a$. The braiding is bilinear and non-degenerate: only the trivial anyon braids trivially with all others.

\emph{Step 1: the vison.} The Hall conductance $\sigma_{xy}=1/2$ implies a distinguished anyon $v$, the vison sourced by a $2\pi$ external magnetic flux, with
\begin{equation}
Q(v)=\tfrac12,\qquad B(v,x)=Q(x)\ \ \text{for every anyon }x.
\end{equation}

\emph{Step 2: an anyon that braids trivially with $a$.} Suppose that two anyons $a,b$ (possibly identical) of charge $1/4$ have $B(a,b)=s=\frac{k}{4}$ mod 1. The anyon $c=\bar v^k b$ then satisfies
\begin{equation}
Q(c)=\frac14-\frac{k}{2},\qquad B(a,c)=s-\frac{k}{4}=0\mod1,
\end{equation}
so that $c$ belongs to the subgroup $a^{\perp}$ of anyons that braid trivially with $a$.

\emph{Step 3: anyons of odd quarter charge have an order divisible by 8.} Let the charge of $x$ be an odd multiple of $1/4$, and let $N$ be its order, so that $x^N$ is local. Since $x^N$ braids trivially with $v$, $B(v,x^N)=NQ(x)$ is an integer, and $N$ is a multiple of 4. Moreover, $N$ cannot be an odd multiple of 4: $x^N$ would then be a local particle of odd charge, hence a fermion, whereas $x^N$ braids trivially with $x$ only if $B(x,x^N)=2Nh_x\in\mathbb Z$, which makes its spin $N^2h_x=(N/2)\,2Nh_x$ an integer. Hence $N$ is a multiple of 8, and in particular $N\ge8$. Both $a$ and $c$ have charges that are odd multiples of $1/4$.

\emph{Step 4: counting.} Non-degeneracy implies $|\mathcal{A}|=\mathrm{order}(a)\times|a^{\perp}|$, and $a^{\perp}$ contains the subgroup generated by $c$. Therefore
\begin{equation}
|\mathcal{A}|\geq\mathrm{order}(a)\times\mathrm{order}(c)\geq64.
\end{equation}

\emph{Saturation.} The bound is saturated for every $s$ by an Abelian order $\mathcal{A}_{\rm charge}$ with $|\mathcal{A}_{\rm charge}|=8$ and $B(a',b')=s-1/8$, stacked with a neutral sector $\mathcal{A}_{\rm neutral}\equiv U(1)_8$ generated by $x$, with $B(x,x)=1/8$: $\mathcal{A}=\mathcal{A}_{\rm charge}\boxtimes\mathcal{A}_{\rm neutral}$, $a=(a',x)$, and $b=(b',x)$. The paired states with even $\nu_{\rm K}$ provide such an $\mathcal{A}_{\rm charge}$: they have eight anyons, and their charge-$e/4$ quasihole $a'$ has $B(a',a')=2h_{a'}=(\nu_{\rm K}+1)/8$, which equals $s-1/8$ for $s=(\nu_{\rm K}+2)/8$ and thus covers every $4s\in\mathbb Z$ as $\nu_{\rm K}$ runs over 0, 2, 4, and 6.

\emph{Finite precision.} The same steps bound how close to a quarter-integer $s$ can lie in a smaller Abelian order. If $|\mathcal{A}|<64$, the order $N$ of $a$ divides $|\mathcal{A}|$ and is a multiple of 8, so that $N\le56$. Since $a^N$ is local, $B(a^N,b)=Ns$ is an integer, i.e., $s$ is a multiple of $1/N$. Because 4 divides $N$, $s$ either equals a quarter-integer, which Step 4 excludes, or differs from every quarter-integer by at least $1/N\ge1/56$. A measured $s$ within less than $1/56\simeq0.018$ of a quarter-integer therefore excludes every Abelian order with fewer than 64 anyons, under the same assumptions; larger Abelian orders remain possible. The criterion applies also near $s=0$.

\section{Realistic factors}
\label{sm:realistic}

Our model assumes point-like anyons with an isotropic parabolic dispersion, a smooth and rotationally symmetric attraction, and no other fields. Here we discuss the corrections from the valley index of the anyons and from the lattice (Sec.~\ref{sm:valley}), which add fine structure; from the Berry curvature of the anyon bands (Sec.~\ref{sm:berry}), the main intrinsic systematic error that we can estimate; and from stray electric fields (Sec.~\ref{sm:stray}), which we find to be the most serious external obstacle.

\subsection{Valley index and lattice}
\label{sm:valley}

The anyons of a fractional Chern insulator carry a valley index, because lattice translations act projectively on them~\cite{Cheng2016,kcm5-hx56,HanVishwanathKhalaf2026}, and the lattice reduces the continuous rotation symmetry of Eq.~\eqref{eq:SH} to a threefold one.

\emph{Valley index.} Mixing the valleys requires a momentum transfer of order the inverse lattice constant, which a smooth attraction cannot supply outside the core. Each level thus becomes a multiplet split only by the core, as in the valley--orbit splitting of donors in silicon~\cite{Kohn1957}. In the limit assumed here, of orbits large compared with the lattice constant of the anyons, this splitting is a fine structure, whose size we do not attempt to estimate. For the protected Coulomb levels, which stay out of the core, it decays rapidly with $|\ell|$. Every dipolar orbit visits the core, and there the fine structure only gives each valley state its own $\nth$.

\emph{Trigonal warping.} The threefold symmetry also enters along the whole orbit, through the trigonal warping $\propto k^3$ of the anyon dispersion, which couples $\ell$ to $\ell\pm3$. Its size relative to the kinetic energy $\propto k^2$ is of order $ka_0$, which is small on large orbits. In the Coulomb spectrum, however, it connects degenerate levels of a chiral subshell, such as the circular orbit $(0,\ell)$ and $(3,\ell-3)$, which only the small deviations from the $1/r$ form split (Sec.~\ref{sm:stray}). The warping thus adds a fine structure, whose size depends on the warping coefficient of the anyon band and which we do not estimate either. Because the dipole selection rules then fix $\ell$ only modulo 3, such mixing appears as weak satellites of the lines, which a fit of the full helicity-resolved spectrum can include.

\subsection{Berry curvature}
\label{sm:berry}

The anomalous velocity of an anyon in a band with Berry curvature $\Omega$ adds to $\Veff$ the term $\frac12\Omega(V'/r)\tilde\ell$~\cite{Zhou2015}, which is odd in $\tilde\ell$ and thus distinguishes the chiralities at long distances, unlike the effects of Sec.~\ref{sm:valley}. Since a shift $\tilde\ell\to\tilde\ell+\delta$ changes the centrifugal term by $\hbar^2\tilde\ell\delta/\mu r^2$, the Berry-curvature term acts as a shift of $\tilde\ell$, and hence of $s$, by
\begin{equation}
\delta=\frac{\mu\,\Omega\,rV'}{2\hbar^2},
\label{eq:berryshift}
\end{equation}
which depends on the radius. For the Coulomb attraction, $\delta=\Omega/2\aB r$, i.e., about $\Omega/2\aB^2\ell^2$ for the levels of the protected circular orbits, $r\simeq\aB\tilde\ell^2$; the rungs, which compare neighboring orbits, see about 1.5 times as much. For the charge-$e/3$ anyons of twisted MoTe$_2$, one flux quantum per moir\'e cell of area $A_{\rm uc}$ gives $\Omega\sim3A_{\rm uc}/2\pi\approx12~{\rm nm}^2$ and shifts of about $0.02$ (levels) and $0.03$ (rungs) at $|\ell|=7$. Unlike $s$, the shift falls off as $1/\ell^2$, so that extrapolating a readout over a few protected $|\ell|$ removes it (Sec.~\ref{sm:coulombchecks} and Table~\ref{tab:coulomb}). For the dipolar attraction, the term, $\frac32\Omega C_3\tilde\ell/r^5$, is steepest at the core edge. To first order, it changes the radial momentum by $-\frac34\hbar\Omega\tilde\ell\,\rD^{1/2}r^{-7/2}$, whose integral is dominated by the core edge and thus enters $\nth$. For a core of radius $r_{\rm c}$,
\begin{equation}
\delta\nth\simeq-\frac{3}{10\pi}\,\tilde\ell\,\frac{\Omega}{r_{\rm c}^2}\Big(\frac{\rD}{r_{\rm c}}\Big)^{1/2}.
\label{eq:Snthberry}
\end{equation}
This shift is odd in $\tilde\ell$: it makes $\nth$ depend on the chirality and separates the partners by an amount that does not vanish as $s\to0$, so that it would mimic $s$ if the fit did not allow a separate $\nth$ for each partner (Sec.~\ref{sm:dipsc}). For $\ell=\pm1$, its ratio to the even difference $4sc$ of Sec.~\ref{sm:dipsc} is about $(3/20s)(\Omega/r_{\rm c}^2)(\rD/r_{\rm c})$, roughly $0.3$ for the parameters of twisted MoTe$_2$ (with the dipolar form extended to the core), and larger for smaller cores.

\subsection{Stray electric fields}
\label{sm:stray}

The extended orbits are strongly polarizable, so that stray in-plane electric fields are the most serious external obstacle. We identify the relevant mixing, quantify the tolerable field in our model of twisted MoTe$_2$, compare it with the fields of residual charges, and list remedies.

\emph{Mixing within a subshell.} An in-plane field $\mathcal E$ couples through $x=r\cos\varphi$, which changes $\ell$ by $\pm1$. It thus does not connect the partners $(0,\pm\ell)$ directly, but it connects the circular orbit $(0,\ell)$ to the level $(1,\ell-1)$, which lies in the same chiral subshell and is degenerate with it in the Coulomb spectrum. With Eq.~\eqref{eq:Shydrogen},
\begin{equation}
|\langle1,\ell-1|x|0,\ell\rangle|=\frac{3\aB}{4}\Big(|\tilde\ell|+\frac12\Big)\big(2|\tilde\ell|\big)^{1/2},
\label{eq:Sxmat}
\end{equation}
i.e., 54~nm for $\ell=7$ in twisted MoTe$_2$. Only the deviations from the $1/r$ form split the two levels: the gates, the Berry curvature, and the core, which is negligible for protected orbits. These splittings are small and can cancel. In the model of Sec.~\ref{sm:coulombchecks} with dual gates at $1~\mu$m, the hard wall at $12\,\aB$, and the first-order Berry term, the splitting $E_{0,\ell}-E_{1,\ell-1}$ is $-0.20~\mu$eV at $\ell=7$ but only $+0.009~\mu$eV at $\ell=9$, where the contributions of the gates and of the Berry curvature nearly cancel; the coupling $Q_+e\mathcal E|x|$ equals it at $\mathcal E=0.34$~V/m. Comparing the coupling with the splitting of opposite subshells, $2s\,\partial E/\partial n=4s\Ry/\tilde n^3\simeq19~\mu$eV, would therefore grossly overestimate the tolerable field.

\emph{Tolerance.} To quantify the effect on the readout, we diagonalize this model in a uniform in-plane field, in a basis of 13 radial states for each $|\ell|\le17$ computed on the logarithmic grid of Sec.~\ref{sm:coulombchecks} out to $1600\,\aB$, and read $s$ from the eigenstates that continue the circular orbits. Extrapolated as in Table~\ref{tab:coulomb}, Eq.~\eqref{eq:Sestimate} returns $s=0.3327$ at zero field and $0.3314$ at $0.5$~V/m. At $1$~V/m, the lines of the upper rungs split into multiplets: for the rung from $|\ell|=8$ to 9, three lines within 20~MHz share the $\sigma^+$ weight, and identifying the circular orbit by its overlap with the unperturbed state or by the strongest line within $2~\mu$eV of the expected energy gives $s=0.325$ and $0.343$, respectively. The tolerable residual field is thus about $0.5$~V/m, nearly three orders of magnitude below the estimate from the splitting of opposite subshells.

\emph{Sources.} A residual charge $e/3$ in hexagonal boron nitride produces 100~V/m at $1~\mu$m, unscreened by the distant gates of the Coulomb protocol. A tolerance of $0.5$~V/m thus requires the nearest residual charge to lie beyond about $14~\mu$m, i.e., residual charge densities $n_{\rm imp}\lesssim5\times10^5$~cm$^{-2}$, since the nearest charge lies at a distance of order $n_{\rm imp}^{-1/2}$. The near-threshold dipolar levels are more sensitive still, although the close gate screens remote charges. For comparison, the flux-grown MoTe$_2$ crystals of recent twisted devices have about $10^9$~cm$^{-2}$ charged defects~\cite{Xu2025SC}.

\emph{Remedies.} Several remedies narrow this gap, none of which we analyze in detail. First, the uniform part of the stray field can be nulled with in-plane electrodes, using the atom's own spectrum as the sensor, as with Rydberg atoms~\cite{Osterwalder1999}. Second, the splittings within a subshell can be enlarged, e.g., by closer gates, provided that the contributions of the gates and of the Berry curvature do not cancel at the $|\ell|$ used; the extrapolated estimate tolerates gates down to about $3r_+$ (Table~\ref{tab:coulomb}). Third, a wider anyon band shrinks the core and lowers the first protected $|\ell|$, so that the orbits used are smaller and less polarizable. Finally, instead of following the strongest line of each rung, one can fit the full helicity-resolved multiplets with the field as an additional unknown; the lowest-line climb of Fig.~\ref{fig:protocols}(a) is the simplest route when the multiplets are resolved and the satellites weak.

\end{document}